\documentclass{article}
\usepackage[margin=2cm]{geometry}
\usepackage[backref=page]{hyperref}
\usepackage[dvipsnames]{xcolor}
\hypersetup{colorlinks,breaklinks,
            linkcolor = RedOrange,
            citecolor = cyan,
            urlcolor = cyan,
            }

\usepackage{amsfonts,amsmath,amssymb}
\usepackage{graphicx} % Required for inserting images
\usepackage{authblk} % For putting in the authors
\usepackage{cite} % for appropriate citation order

\usepackage{tikz}
\usetikzlibrary{positioning,arrows.meta}

\usepackage{braket}

\newcommand{\aff}[1]{\widehat{\mathfrak{#1}}}

\newcommand{\id}{\mathbf{1}}
\newcommand{\pbc}{\mathsf{PBC}}
\newcommand{\obc}{\mathsf{OBC}}
\newcommand{\ii}{\mathsf{i}}

\newcommand{\XX}{\mathsf{XX}}
\newcommand{\XXZ}{\mathsf{XXZ}}
\newcommand{\dXX}{\widetilde{\mathsf{XX} }}
\newcommand{\dM}{\widetilde{\mathsf{M} }}
\newcommand{\xM}{{\mathsf{M} }}
\newcommand{\xW}{{\mathsf{W} }}
\newcommand{\cM}{\mathcal{M}}
\newcommand{\cW}{\mathcal{W}}

\newcommand{\bd}[1]{\mathsf{#1}}
\newcommand{\cft}{\mathsf{CFT}}
\newcommand{\bcft}{\mathsf{BCFT}}

\newcommand{\cyl}{\mathsf{cyl}}
\newcommand{\ons}{\mathsf{Ons}}

\newcommand{\ee}{\mathfrak{e}}
\newcommand{\ff}{\mathfrak{f}}
\newcommand{\hh}{\mathfrak{h}}
\newcommand{\Bs}{\mathcal{B}}
\newcommand{\Bsx}{\mathsf{B}}
\newcommand{\Bsl}{\mathfrak{b}(\aff{sl}_2)}

\newcommand{\dd}{\mathrm{d}}

\usepackage{mathtools}

\makeatletter
\DeclareFontFamily{OMX}{MnSymbolE}{}
\DeclareSymbolFont{MnLargeSymbols}{OMX}{MnSymbolE}{m}{n}
\SetSymbolFont{MnLargeSymbols}{bold}{OMX}{MnSymbolE}{b}{n}
\DeclareFontShape{OMX}{MnSymbolE}{m}{n}{
    <-6>  MnSymbolE5
   <6-7>  MnSymbolE6
   <7-8>  MnSymbolE7
   <8-9>  MnSymbolE8
   <9-10> MnSymbolE9
  <10-12> MnSymbolE10
  <12->   MnSymbolE12
}{}
\DeclareFontShape{OMX}{MnSymbolE}{b}{n}{
    <-6>  MnSymbolE-Bold5
   <6-7>  MnSymbolE-Bold6
   <7-8>  MnSymbolE-Bold7
   <8-9>  MnSymbolE-Bold8
   <9-10> MnSymbolE-Bold9
  <10-12> MnSymbolE-Bold10
  <12->   MnSymbolE-Bold12
}{}

\let\llangle\@undefined
\let\rrangle\@undefined
\DeclareMathDelimiter{\llangle}{\mathopen}%
                     {MnLargeSymbols}{'164}{MnLargeSymbols}{'164}
\DeclareMathDelimiter{\rrangle}{\mathclose}%
                     {MnLargeSymbols}{'171}{MnLargeSymbols}{'171}
\makeatother

\DeclarePairedDelimiter\ishiket{\lvert}{\rrangle}

\DeclarePairedDelimiter\floor{\lfloor}{\rfloor}

\usepackage{cleveref}
\title{The Onsager algebra in conformal field theory I: The XX chain
}

\author[1]{Jared Heymann\thanks{\href{mailto:jared.heymann@student.unimelb.edu.au}{\texttt{jared.heymann@student.unimelb.edu.au}}}}

\author[2]{Yuan Miao\thanks{\href{mailto:yuan.miao@phys.ens.fr}{\texttt{yuan.miao@phys.ens.fr}}}}

\author[1]{Thomas Quella\thanks{\href{mailto:Thomas.Quella@unimelb.edu.au}{\texttt{Thomas.Quella@unimelb.edu.au}}}}

\affil[1]{School of Mathematics and Statistics\\
The University of Melbourne\\
Parkville, VIC 3010, Australia}

\affil[2]{Laboratoire de Physique de l’Ecole Normale Supérieure\\ ENS, Université PSL, CNRS, Sorbonne Université, Université Paris Cité, Paris, France}

\date{\today}

\begin{document}

\maketitle
\begin{abstract}
The Onsager algebra is a symmetry of the $1+1$d $\XX$ model, generated by two integer-quantised, non-commuting $U(1)$ charges.
In the continuum conformal field theory, the Dirac fermion or $\aff{u}(1)_2$ compactified free boson, these $U(1)$ charges commute and the non-abelian structure appears to be lost.
We show that the Onsager algebra survives in a different form.
With certain open boundary conditions, the $\XX$ model has an extended symmetry, a subalgebra of the Onsager algebra that realises the Borel subalgebra of the $\mathfrak{sl}_2$ loop algebra.
In the periodic chain, the Onsager algebra is generated by two of these Borel subalgebras, which do not commute. In the continuum, the two non-commuting Borel subalgebras flow to a subalgebra of the chiral and anti-chiral zero-mode algebra of $\aff{u}(1)_2$.
In the $\XX$ model, the Onsager algebra enforces irreducible multiplets of dimension $2^n$ for non-negative integers $n$; in the continuum, the same multiplets are enforced by the aforementioned subalgebra of $\aff{u}(1)_2 \times \overline{\aff{u}(1)_2}$.
In the sequel to this work, we will show how this correspondence generalises to Vernier, O'Brien, and Fendley's $N$-state clock models [\href{https://arxiv.org/abs/1812.09091}{J.Stat.Mech.\ 1904 (2019) 043107}], and the corresponding conformal field theory descriptions.
\end{abstract}

\tableofcontents
\section{Introduction} \label{sec:introduction}
Understanding the relation between finite-size quantum lattice models and their continuum description as a quantum field theory is a recurring theme in mathematical physics.
Sometimes this correspondence can be made precise by identifying similar algebraic structures in the quantum lattice model and the continuum quantum field theory \cite{Koo:1993wz, Pasquier:1989kd}.
Moreover, identifying and studying algebraic structures on the lattice can motivate these structures in the quantum field theory.
A prominent example of this is the Haldane--Shastry long-range spin model in $1+1$d \cite{Haldane:1987gg, SriramShastry:1987wdh}.
Despite the long-range $1/r^2$ interactions, the Haldane--Shastry spin chain is exactly solvable and possesses the $\mathfrak{sl}_2$ Yangian symmetry.
The Yangian symmetry on the lattice motivated the identification of the Yangian symmetry in the continuum $SU(2)$ Wess--Zumino--Witten model at level $1$ \cite{Haldane:1992sj}, leading to a quasiparticle interpretation of the continuum model \cite{Bouwknegt:1994sj}.
Sometimes lattice models can offer insight into even more complicated algebras.
For instance, Ref.~\cite{Gainutdinov:2012qy} aimed to understand $W$-algebras for logarithmic conformal field theories by studying lattice realisations of these $\cft$s; in particular, the authors studied the $\XX$ model with imaginary (quantum-group-invariant) boundary magnetic fields, which flows to the symplectic fermion $\cft$ at central charge $c=-2$.

In this manuscript, we determine how the Onsager algebra in the $\XX$ lattice model manifests itself in the continuum limit, which is described by the Dirac fermion $\cft$ (or equivalently the compactified free boson $\cft$). Almost a decade ago, Ref.~\cite{Vernier:2018han} showed that the Onsager algebra is a symmetry algebra of the $\XX$ model and certain $N$-state generalisations of the $\XX$ model.
In these settings, the Onsager algebra is generated by two integer-quantised $U(1)$ charges that are exchanged under a duality transformation.
Abstractly, the Onsager algebra is an infinite-dimensional Lie algebra~\cite{Onsager:1943jn, Davies:1990ons, elchaar2012onsager}.
In contrast, on a finite lattice it is a large non-abelian symmetry, leading to irreducible multiplets of dimension $2^n$, for $n$ a non-negative integer \cite{Vernier:2018han, Miao:2020irt, Miao:2021pyh}.

Previous work has discussed the continuum limit of the Onsager algebra in the $\XX$ model and related models (for recent works on Onsager algebras and their continuum limits in various settings, see \cite{Pace:2024oys,Chatterjee:2024gje,Kourkoulou:2026lzx,Misumi:2026xfu,Lew-Smith:2026jqb,Pace:2025rfu}).
Ref.~\cite{Vernier:2018han} argued that the Onsager algebra would survive in the continuum because degeneracies greater than $2^n$ are present in the $\cft$ spectra describing the low-energy spectrum of the $\XX$ model and its $N$-state generalisations.
However, previous literature that studies the continuum limit of the Onsager algebra in the $\XX$ model generally focuses on the fate of the non-commuting $U(1)$ charges \cite{Pace:2024oys, Chatterjee:2024gje}.
In the continuum limit, the $U(1)$ charges commute: the Onsager algebra collapses and its non-abelian structure seems to be lost (see \cite{Kourkoulou:2026lzx} for similar analysis in $3+1$d lattice fermions).
The goal of this paper is to show that some of the algebraic structure can be retained in the continuum by taking appropriate linear combinations of the Onsager generators.

The continuum limit of the $\XX$ model is described by the Dirac fermion $\cft$, which is equivalent to the compactified free boson $\cft$ at radius $R=2$ \cite{Ginsparg:1988ui} (in the conventions where the self-dual radius is $R = \sqrt{2}$ \cite{DiFrancesco:1997nk}).
This $\cft$ is known to be rational \cite{Dijkgraaf:1987vp}: the Heisenberg algebra,\footnote{Also referred to as a $U(1)$ Kac--Moody algebra in the physics literature (see, for instance, \cite{Fradkin:2013anc,2017RvMP...89b5005H}).} generated by $J(z)$, is extended by two spin-$2$ vertex operators $W^\pm(z)$ to so-called $\aff{u}(1)_2$ \cite{DiFrancesco:1997nk}.
The chiral algebra $\aff{u}(1)_2$ has generating fields $\{J(z),\; W^+(z),\; W^-(z)\}$.
In this manuscript, we show that the Onsager algebra $\ons$ in the $\XX$ model flows to the Lie algebra generated by the zero modes of the chiral and anti-chiral $\aff{u}(1)_2$ generating fields:
\begin{equation}
    \ons \ \longrightarrow\ \Bs \oplus \overline{\Bs} \subset \text{zero-mode algebra of } \aff{u}(1)_2 \times \overline{\aff{u}(1)_2}\;,
\end{equation}
where $\Bs := \langle J_0,\; W_0^+,\; W_0^- \rangle_{\mathrm{Lie}}$ is the Lie algebra of the zero modes of the $\aff{u}(1)_2$ generating fields, and the overline denotes the anti-chiral sector.
We show that the algebra $\Bs$ is isomorphic to the Borel subalgebra of the $\mathfrak{sl}_2$ loop algebra, denoted by $\Bsl$, 
where we think of $\aff{sl}_2$ as the affinisation of $\mathfrak{sl}_2$ at level zero. In particular, we show that the Onsager algebra contains two subalgebras, $\Bsx^\xM$ and $\Bsx^\xW$, both isomorphic to $\Bsl$. The algebras
$\Bsx^{\xM}$ and $\Bsx^{\xW}$ do not commute and flow to $\cft$ algebras $\Bs^\cM$ and $\Bs^\cW$.
The $\cft$ algebras, $\Bs^\cM$ and $\Bs^\cW$, do not commute because they are built from linear combinations of the chiral and anti-chiral zero-mode algebras of $\aff{u}(1)_2$.
Certain combinations of generators and commutators of $\Bs^\cM$ and $\Bs^\cW$ recover the commuting chiral and anti-chiral zero-mode algebras, $\Bs \oplus \overline{\Bs}$. A schematic of our results is shown in \cref{fig:lattice-cft-symmetry}.

This correspondence is motivated by studying the open boundary $\XX$ model and the corresponding boundary $\cft$ ($\bcft$).
With periodic boundary conditions ($\pbc$), the Onsager algebra is harder to interpret: the integer-quantised charges, including the momentum and winding charges, do not commute \cite{Pace:2024oys, Vernier:2018han}, and the algebra has no obvious $\cft$ counterpart.
We find that this difficulty can be circumvented by studying a chain with open boundary conditions ($\obc$) that preserve only the momentum or winding charge; this effectively eliminates `half' of the Onsager algebra elements, resulting in a symmetry of a fixed-point subalgebra of the Onsager algebra in the periodic setting. 
If any other Onsager algebra elements are symmetries of the $\obc$ chain, we can infer that they extend the $U(1)$ symmetry generated by the momentum or winding charge.
The same halving occurs in boundary conformal field theory: a boundary condition glues left- and right-moving chiral algebras, leaving a single chiral algebra, whose zero modes generate the symmetries of the Hamiltonian \cite{Cardy:2004hm, Cardy:1989ir}.

The presence of the Borel subalgebras in $\ons$ is natural, given that $\ons$ can be realised as a fixed-point subalgebra of the $\mathfrak{sl}_2$ loop algebra \cite{Davies:1990ons, Date:2000quot}.
In fact, $\mathfrak{sl}_2$ loop algebra symmetries in the $\XX$ model are well known and have previously been studied in the literature \cite{Deguchi:1999rq, Fabricius:2000yx, Korff:2001hj, Korff:2003aux}.
However, the $\mathfrak{sl}_2$ loop algebra symmetry in the literature is the symmetry of the Hamiltonian within certain magnetisation sectors, while our Borel subalgebra symmetry is a true symmetry of the Hamiltonian in the entire physical Hilbert space, similar to the Onsager case with periodic boundary~\cite{Vernier:2018han, Miao:2021pyh, Vernier:2026kxf}. Similarly, conserved operators in the Dirac fermion $\cft$ are abundant: it is known that this $\cft$ has a $W_{1+\infty}$ chiral algebra \cite{Kac:1993zg, Frenkel:1994em}.
However, the $W_{1+\infty}$ algebra only contains charge-zero operators, whereas our Borel subalgebra contains charged operators.
Our chiral and anti-chiral Borel subalgebras, $\Bs \oplus \overline{\Bs}$, are presumably the conformal limit of LeClair's \cite{LeClair:1993zj} $\mathfrak{sl}_2$ loop algebra in the massive Dirac fermion (but we do not make this correspondence precise in this manuscript).
Moreover, we show how $\Bs \oplus \overline{\Bs}$ are realised directly from the zero-mode algebra of $\aff{u}(1)_2 \times \overline{\aff{u}(1)}_2$, which is an essential observation for the sequel to the manuscript, where we extend our analysis beyond the $\XX$ model to the $N$-state models in Ref.~\cite{Vernier:2018han}.

The manuscript is outlined as follows.
In \cref{sec:cft-XX-model} we review relevant aspects of the Onsager algebra, compactified free boson $\cft$, boundary $\cft$ and the Borel subalgebra of the $\mathfrak{sl}_2$ loop algebra.
Next, in \cref{sec:open-part}, we systematically compare the $\obc$ $\XX$ model partition functions with $\bcft$ partition functions.
With no boundary fields, we show that an extended symmetry algebra is present and realises $\Bsl$.
We show how this algebra can be constructed directly in the $\bcft$ from the zero-modes of the extended chiral algebra.
In \cref{sec:periodic-part} we extend this analysis to the $\pbc$ $\XX$ model and bulk $\cft$.

\begin{figure}[t]
\centering
\begin{tikzpicture}[
    >=Latex,
    every node/.style={align=center},
    algebra/.style={
        draw,
        rounded corners=2pt,
        minimum width=4cm,
        minimum height=1.1cm,
        inner sep=6pt
    }
]

% Column headings
\node at (-3.8,4.45)
    {\textbf{Open boundary conditions}};
\node at (3.8,4.45)
    {\textbf{Periodic boundary conditions}};

% Lattice models
\node (obc) at (-3.8,3.65) {XX model};
\node (pbc) at (3.8,3.65) {XX model};

% Microscopic symmetries
\node (opencharges) at (-3.8,2.75)
    {Conserved charges};

\node (onsager) at (3.8,2.75)
    {Onsager algebra, $\ons$};

% Lattice Borel algebras
\node[algebra,anchor=south] (lato) at (-3.8,0.45)
    {$\Bsx$\\
     \small Open-chain Borel};

\node[algebra,anchor=south] (latp) at (3.8,0.45)
    {$\langle \Bsx^\xM,\; \Bsx^\xW\rangle_{\mathrm{Lie}} \simeq \ons$};

% Lattice-CFT separation
\draw[dashed,gray] (-6.3,-0.3) -- (6.3,-0.3);

\node[anchor=south west] at (-6.3,-0.3)
    {\small Lattice};

\node[anchor=north west] at (-6.3,-0.3)
    {\small CFT};

\node[draw,rounded corners=2pt,fill=white,inner sep=5pt] (degen) at (0,-0.3)
    {$2^n$\\degeneracies};

% Continuum Borel algebras
\node[algebra] (cfto) at (-3.8,-1.6)
    {$\Bs$\\
     \small Single chiral sector};

\node[algebra] (cftp) at (3.8,-1.6)
    {$\langle \Bs^\cM,\; \Bs^\cW \rangle_{\mathrm{Lie}} \simeq \Bs
       \oplus
       \overline{\Bs}$\\
     \small Two chiral sectors};

% CFTs
\node (boundary) at (-3.8,-3.2)
    {Boundary $\cft$\\
     $\widehat{\mathfrak u}(1)_2$};

\node (bulk) at (3.8,-3.2)
    {Bulk $\cft$\\
     $\aff{u}(1)_2
      \times
      \overline{\aff{u}(1)_2}$};

% Lattice arrows
\draw[->] (obc) -- (opencharges);
\draw[->] (pbc) -- (onsager);
\draw[->] (opencharges) -- (lato);
\draw[->] (onsager) -- (latp);

% Scaling limit arrows
\draw[->,thick] (lato) --
    node[right,font=\small] {Continuum\\limit} (cfto);
\draw[->,thick] (latp) --
    node[right,font=\small] {Continuum\\limit} (cftp);

% Degeneracies
\draw[->] (lato.south east) -- (degen.north west);
\draw[->] (cftp.north west) -- (degen.south east);
\draw[->] (cfto.north east) -- (degen.south west);
\draw[->] (latp.south west) -- (degen.north east);

% CFT zero-mode construction
\draw[->] (boundary) --
    node[right,font=\small] {Zero mode subalgebra} (cfto);

\draw[->] (bulk) --
    node[right,font=\small] {Zero mode subalgebra} (cftp);

\end{tikzpicture}
\caption{Correspondence between the lattice and
continuum symmetry algebras of the XX model with
open and periodic boundary conditions.
The algebras realise ($\Bsx$ on the lattice) or are isomorphic ($\Bs$ in the continuum) to a Borel subalgebra $\Bsl$ of the $\mathfrak{sl}_2$ loop algebra, where $\Bsx$ stands for an algebra on the lattice, while $\Bs$ is an algebra in the continuum.
Superscripts (if present) indicate whether the momentum or winding charge is present in the relevant Borel subalgebra.
}
\label{fig:lattice-cft-symmetry}
\end{figure}

%%%%%%%%%%%%%%%%%%%%%%%%%%%%%%%%%%%%%%%%%%%%%%%%%%%%%%%%%%%%%%%%%
%%%%%%%%%%%%%%%%%%%%%%%%%%%%%%%%%%%%%%%%%%%%%%%%%%%%%%%%%%%%%%%%%
%%%%%%%%%%%%%%%%%%%%%%%%%%%%%%%%%%%%%%%%%%%%%%%%%%%%%%%%%%%%%%%%%

\section{Background} \label{sec:cft-XX-model}
We now review the Onsager algebra in the $\XX$ model; the relevant conformal field theory ($\cft$) of the compactified free boson and its relation to the $\XX$ model \cite{EggertAffleck1995,1999JPhA...32..191B,BilsteinUlrich2000,Alcaraz:1988tv,Alcaraz:1989pg,DiFrancesco:1988xza}; and the Borel subalgebra of the $\mathfrak{sl}_2$ loop algebra, and its finite-dimensional representations relevant for this manuscript.

\subsection{Onsager algebra} \label{sec:Onsager}
Consider the $\XX$ model on a chain of $L$ sites with $\pbc$,
\begin{equation}
    H_\XX^\pbc = \sum_{j=1}^L(X_j X_{j+1} + Y_j Y_{j+1})\;.
\end{equation}
In the above, $X_j$, $Y_j$ and $Z_j$ are the standard Pauli matrices acting non-trivially on site $j$ and as the identity on all other sites.
For $L$ even, the $\XX$ model was shown to possess the Onsager algebra symmetry, denoted by $\ons$~\cite{Vernier:2018han, Miao:2021pyh}.
The infinite-dimensional Lie algebra $\ons$ has numerous presentations (see Refs.~\cite{Miao:2021pyh, elchaar2012onsager}).
One presentation \cite{Pace:2024oys} emphasises the role played by the integer-quantised momentum $Q_\xM^\pbc$ and winding charge $Q_\xW^\pbc$:
\begin{equation}
\begin{aligned}
    Q_\xM^\pbc &= \frac{1}{2}\sum_{j=1}^L Z_j\;, \\
    Q_\xW^\pbc &= \frac{1}{4} \sum_{n=1}^{L/2}(X_{2n} Y_{2n+1} - Y_{2n+1} X_{2n+2})\;,
\end{aligned}
\end{equation}
where $Z_j$ is the Pauli-$z$ matrix acting on site $j$.
This presentation has generators $\{Q_n,\; G_n \mid n \in \mathbb{Z} \}$, subject to the relations
\begin{equation}
    [Q_n, Q_m] = \ii G_{m-n}\;, \quad [G_n,G_m] =0\;, \quad [Q_n, G_m] = 2 \ii(Q_{n-m} -Q_{n+m})\;,
\end{equation}
with $Q_0 = Q_\xM^\pbc$ and $Q_1 = 2 Q_\xW^\pbc$.
In this manuscript, we find an alternate presentation \cite{Vernier:2018han, Miao:2021pyh} more useful.
The generators of $\ons$ are denoted by $\{A_m^r \mid r \in \{0,+,-\},\, m \in \mathbb{Z} \}$ and are subject to the relations
\begin{equation}
\begin{aligned}
  A_{-m}^0  &= A_m^0, \quad  A_{-m}^\pm = - A_m^\pm\;, \\
  [A_m^r,A_n^r] &= 0\;, \\
  [A_m^-,A_n^+] &= A_{n+m}^0 - A_{n-m}^0\;, \\
  [A_m^-,A_n^0] &= 2(A_{n+m}^- - A_{n-m}^-)\;, \\
  [A_m^+, A_n^0] &= 2 (A_{n-m}^+ - A_{n+m}^+)\;. \label{eq:Onsager-relations}
\end{aligned}
\end{equation}
For the $\XX$ model with $\pbc$, the explicit form of these generators is known to be \cite[Appendix E]{Miao:2021pyh}
\begin{equation}\label{eq:Onsager-gens-xx}
\begin{aligned}
    A_m^0 &=  \ii \sum_{j=1}^L \left[(-\ii)^{m-1} \sigma_j^+ Z_{j+1} \cdots Z_{j+m-1} \sigma_{j+m}^- -  \ii^{m-1} \sigma_j^- Z_{j+1} \dots Z_{j+m-1} \sigma_{j+m}^+ \right]\;, \\
    A_m^- & =\ii \sum_{j=1}^L(-\ii)^{m-1}(-1)^j \sigma_j^- Z_{j+1} \cdots Z_{j+m-1} \sigma_{j+m}^-\;, \\
    A_m^+ &= (A_m^-)^\dagger \;.
\end{aligned}
\end{equation}
In the above, $\sigma_j^\pm = (X_j \pm \ii Y_j)/2$ and, to be explicit, $A_0^0 = \sum_{j=1}^L Z_j$.
In terms of these generators, the integer-quantised momentum and winding charges of the $\XX$ model are
\begin{equation}
\begin{aligned}
     Q_{\xM}^{\pbc} &= \frac{1}{2}A_0^0\;, \\
     Q_{\xW}^{\pbc} &= \frac{1}{4}(A_1^0  + A_1^+ +A_1^-)\;.
\end{aligned}
\end{equation}
\subsection{Free boson review}
A comprehensive review of the compactified free boson is available in standard references, such as Ref.~\cite{DiFrancesco:1997nk,Ginsparg:1988ui}.
We follow notation in Ref.~\cite{DiFrancesco:1997nk}.

We consider a compact free boson $\varphi$ with radius $R$, $\varphi(z,\bar{z}) \sim \varphi(z,\bar{z}) + 2 \pi R$. For generic radii $R$, the chiral algebra is the Heisenberg algebra $\aff{u}(1)$ generated by the spin-1 current $J(z) = \ii \partial \varphi(z,\bar{z})$.
From the Heisenberg algebra's perspective, the primary operators are vertex operators 
\begin{equation}
    V_{n,w} =\; : e^{\ii \left(\frac{n}{R} + \frac{ w R}{2} \right) \varphi }e^{\ii \left(\frac{n}{R} - \frac{ w R}{2}\right) \overline{\varphi}}:\;,
\end{equation}
where $n,w \in \mathbb{Z}$ and we split the field $\varphi$ into its holomorphic and anti-holomorphic components; these have conformal weights
\begin{equation}\label{eq:boson-weights}
    (h,\overline{h}) = \left( \frac{1}{2} \left(\frac{n}{R} + \frac{w R}{2}\right)^2,\; \frac{1}{2} \left( \frac{n}{R} - \frac{ w R}{2}\right)^2\right)\;. 
\end{equation}
The terms $Q:=n/R + wR/2$ and $\overline{Q} = n/R - wR/2$ are referred to as chiral and anti-chiral $\mathfrak{u}(1)$ charges.

For $R = \sqrt{ 2 k}$, with $k \in \mathbb{Z}_{>0}$, the chiral algebra is extended beyond the Heisenberg algebra.
For these values of $R$, note that $V_{w k, w}$ has conformal weight $(h,\bar{h}) = (k w^2,0)$.
The additional holomorphic, integer-spin-$k w^2$ fields indicate that the chiral algebra can be extended. 
This extended algebra will be referred to as $\aff{u}(1)_k$ and is generated by the spin-1 Heisenberg current $J(z)$ and the two spin-$k$ vertex operators $W^\pm(z)$ that are given by
\begin{equation}
    J(z) = \ii \partial \varphi(z) \quad \text{ and } \quad W^\pm(z) :=\; :e^{\pm \ii \sqrt{ 2 k}\, \varphi(z)}:\;,
\end{equation}
where $:\;\cdot\;:$ denotes normal ordering.
Similar generators also exist for the anti-chiral part of the $\cft$.
\smallskip

The spin-$k$ vertex operators $W^\pm(z)$ are charged under the chiral $U(1)$ charge $Q = \oint dz \, \ii \partial \varphi/2\pi \ii$ by $\pm \sqrt{2k}$,
\begin{align}
  \bigl[Q, W^\pm(z)\bigr] = \pm \sqrt{2 k }\,W^\pm(z)\;. \label{eq:u1k-ladder}
\end{align}
In our conventions, the relations between the (anti-)chiral $\mathfrak{u}(1)$ charges $Q$ ($\overline{Q}$) and the \emph{integer}-quantised momentum and winding charges are 
\begin{align}
  Q_{\cM} &= \frac{\sqrt{2 k}}{2}(Q + \overline{Q})
  \quad\text{ and }\quad
  Q_{\cW} = \frac{1}{\sqrt{2k}}(Q - \overline{Q})\;. \label{eq:cft-charges}
\end{align}
The normalizations are chosen such that the vertex operators $V_{n,w}$ have momentum charge $n$ and winding charge $w$.
The $\XX$ model flows to the compactified free boson $\cft$ with radius $R = 2$, corresponding to the $\aff{u}(1)_2$ $\cft$.

\subsection{Free boson \texorpdfstring{$\bcft$}{BCFT}}\label{sc:FreeBosonBCFT}
We now review standard results on the boundary conformal field theory ($\bcft$) of the compactified free boson.
Throughout this subsection, we follow the conventions of Ref.~\cite{Cappelli:2002wq}.\footnote{Our conventions correspond to setting $\alpha'=2$ in Ref.~\cite{Cappelli:2002wq}.}
Our aim is to identify the conformal boundary conditions that preserve an extended chiral symmetry, because these are the boundary conditions we match to the $\obc$ $\XX$ model in \cref{sec:XX-obc}.

\paragraph{Boundary conditions.} A conformal boundary condition has to satisfy a so-called gluing condition $\Omega$ that preserves (i) conformal symmetry and (ii) a desired symmetry algebra \cite{Cardy:1989ir,Cardy:2004hm}. 
We will denote the chiral algebra of the $\cft$ by $\mathcal{A}$, such that the symmetry algebra of the full $\cft$ is $\mathcal{A}\times \overline{\mathcal{A}}$, where the bar denotes the algebra for the anti-holomorphic sector.
For our purposes, the symmetry algebra will be the Heisenberg algebra $\aff{u}(1)$ generated by the spin-$1$ current $J(z)$, or the extended algebra $\aff{u}(1)_k$, generated by $J(z)$ and $W^\pm(z)$. 
Focusing on the latter case, conformal boundary states that preserve $\mathcal{A}$ with a gluing automorphism $\Omega$ must satisfy
\begin{subequations}
  \label{eq:boundary-gluing}
\begin{align}
    \label{eq:boundary-gluing1}
    \bigl[J_n + \Omega(\overline{J}_{-n})\bigr] \ket{\bd{B}} & =0\;,\\
    \label{eq:boundary-gluing2}
    \bigl[W_n^\pm - (-1)^{k}\Omega (\overline{W}^\pm_{-n})\bigr] \ket{\bd{B}} & =0\;,
\end{align}
\end{subequations}
for all $n \in \mathbb{Z}$. In the above, $J_n$ and $W_n^\pm$ denote the oscillator modes of the neutral spin-$1$ and the charged spin-$k$ currents.\footnote{
The $n$-th mode of a field $\phi(z)$ of conformal weight $h$ is $\phi_n = \oint (dz/2\pi \ii)  z^{h+n-1} \phi(z)$ \cite{Ginsparg:1988ui,DiFrancesco:1997nk}.
}
For $\mathcal{A}=\aff{u}(1)$ the currents $W^\pm$ are absent and the second condition in \cref{eq:boundary-gluing} is dropped.
We assume that $\Omega$ is compatible with the Sugawara construction \cite{Sugawara:1967rw,Sommerfield:1968pk,DiFrancesco:1997nk} in the sense that a boundary condition satisfying \cref{eq:boundary-gluing} is automatically a conformal boundary condition. Additionally, note that \cref{eq:boundary-gluing1} means that the boundary condition preserves the momentum charge ($\Omega = \id$), or winding charge ($\Omega = -\id$) -- both $U(1)$ charges cannot simultaneously be preserved because of their mixed anomaly \cite{Choi:2023xjw}. Once the sign in the automorphism for the $\aff{u}(1)$ current is fixed in terms of $\Omega(\overline{J})=\pm\overline{J}$, the automorphism on the charged operators needs to be implemented by $\Omega(\overline{W}^\epsilon)=\overline{W}^{\pm\epsilon}$ for consistency (up to a complex conjugate pair of phases as prefactors).
\medskip

For a generic radius of the free boson, the only currents are the spin-$1$ currents $J(z)$ and $\overline{J}(\bar{z})$.
The current $J(z)$ generates the Heisenberg symmetry algebra, and boundary conditions that preserve this symmetry are known as Dirichlet, $\Omega = -\id$, and Neumann, $\Omega = +\id$.
Both the Dirichlet boundary states $\ket{D(\theta)}$ and the Neumann boundary states $\ket{N(\Phi)}$ are parameterised by angles $\theta$ and $\Phi$ taking values in $[0, 2\pi)$, respectively:
\begin{align}
    \ket{D(\theta)} &= \sqrt{\frac{1}{R}} \sum_{n\in \mathbb{Z}} e^{\ii n \theta} \ishiket{n,0}{}_D\;,\\
    \ket{N(\Phi)} &= \sqrt{\frac{R}{2}} \sum_{m\in \mathbb{Z}} e^{\ii m \Phi} \ishiket{0,m}{}_N\;, \label{eq:Neumann-angular}
\end{align}
where $ \ishiket{n,0}_D$ and $\ishiket{0,m}_N$ are the so-called Ishibashi states \cite{Ishibashi:1988kg} with $n$ or $m$ units of momentum or winding, respectively \cite{Recknagel:2013uja}.
With these angular variables we see that the momentum and winding symmetries rotate the boundary states along the circle: $e^{\ii \alpha Q_{\cM}} \ket{D(\theta)} = \ket{D(\theta + \alpha)}$ and $e^{\ii \beta Q_{\cW}} \ket{N(\Phi)} = \ket{N(\Phi+ \beta)}$ for $\alpha,\beta \in [0, 2\pi)$.

In this manuscript, we will only consider open boundary partition functions where both boundary conditions are of Neumann ($Z_{NN}$) or Dirichlet ($Z_{DD}$) type. We do not consider mixed boundary conditions, Dirichlet-Neumann or Neumann-Dirichlet, because no $U(1)$ symmetry is present \cite{Choi:2023xjw}.
The Dirichlet-Dirichlet (DD) and Neumann-Neumann (NN) partition functions are
\begin{align}
    Z_{D(\theta) D(\theta')}(q) = \frac{1}{\eta(q)} \sum_{m \in \mathbb{Z}} q^{\frac{R^2}{2} \left(m + \frac{\Delta\theta }{2\pi}\right)^2}\;,\label{eq:DD-partition-functions}\\
    Z_{N(\Phi) N(\Phi')}(q) = \frac{1}{\eta(q)} \sum_{m \in \mathbb{Z}} q^{\frac{2}{R^2} \left(m + \frac{\Delta\Phi}{2\pi}\right)^2}\;,\label{eq:NN-DD-partition-functions}
\end{align}
where $\Delta \theta = \theta - \theta'$ and $\Delta \Phi = \Phi - \Phi'$.
The DD partition function is related to the NN partition function by $T$-duality \cite{Giveon:1994fu,Dai:1989ua,Horava:1989vt}, which interchanges the angular variables $\theta$ and $\Phi$, and inverts the radius $R \to 2/R$.

As stated in the previous subsection, when $R^2 = 2k$, for $k\in \mathbb{Z}_{>0}$, the Heisenberg algebra is extended by two spin-$k$ fields to $\aff{u}(1)_k$ (with the $\XX$ model corresponding to $k=2$).
At these radii, $\bcft$ partition functions can enjoy the extended $\aff{u}(1)_k$ symmetry.
The presence of this symmetry is apparent if the $\bcft$ partition function arranges itself into characters of $\aff{u}(1)_k$, signalling that the boundary states also satisfy the gluing condition \labelcref{eq:boundary-gluing2} for the extended chiral algebra.
The unspecialised characters for $\aff{u}(1)_k$ are \cite{Fuchs:2007tx}
\begin{align}
    \chi_l^{(k)}(q;y) = \frac{1}{\eta(q)}\sum_{n} q^{k\left( n + \frac{l}{2k}\right)^2}y^{\frac{ l + 2 k n}{\sqrt{2k}}}\;, \label{eq:u1k-character}
\end{align}
where $ l \in \{-k+1,\dots ,k\}$.
Note that the specialised characters for opposite $l$ are equal, $\chi_{+l}^{(k)}(q;1)= \chi_{-l}^{(k)}(q;1) $, whereas the unspecialised characters differ.
In the unspecialised character \labelcref{eq:u1k-character}, the fugacity $y$ keeps track of the chiral $U(1)$ charge $Q$.
The momentum and winding charges of the boundary theory are obtained by an appropriate rescaling of the chiral $U(1)$ charge: $y_{\cM}^{\frac{\sqrt{2k}}{2}}:= y$ and $y_{\cW}^{\frac{1}{\sqrt{2k}}}:= y$.

An extended $\aff{u}(1)_k$ symmetry occurs for the DD partition function when $\Delta \theta = \pi r/k$, for $r \in \mathbb{Z}_{2k}$ \cite{Affleck:2000ws,Cappelli:2002wq}.
In this case,
\begin{equation}
    Z_{D(\pi r/k) D(0)}(q) = \chi_r^{(k)}(q)\;.
\end{equation}
Similarly, the NN partition function with $\Delta \Phi = 0$ or $\pi$ arranges itself into $\aff{u}(1)_k$ characters \cite{Affleck:2000ws}:
\begin{equation}
    \begin{aligned}
        Z_{N(0)N(0)}(q) &= \sum_{\substack{r = -k+1\\r \text{ even}}}^k \chi_r^{(k)}(q)\;, \\
        Z_{N(\pi) N(0)}(q) &= \sum_{\substack{r = -k+1 \\ r \text{ odd}}}^k \chi_r^{(k)}(q)\;.
    \end{aligned}
\end{equation}

We now focus on $\aff{u}(1)_2$, which describes the $\XX$ model, corresponding to $R=2$.
The DD partition function with $\Delta \theta = \pi r/2$ for $ r\in \mathbb{Z}_{4}$ arranges itself into $\aff{u}(1)_2$ characters,
\begin{align}
    Z_{D(\pi r/2) D(0)}(q) = \chi_r^{(2)}(q)\;. \label{eq:dirichlet-u1k}
\end{align}
Likewise, the NN partition function with $\Delta \Phi = 0$ or $\pi$ also arranges itself into $\aff{u}(1)_2$ characters,
\begin{align}
    Z_{N(0) N(0)}(q) &= \chi_0^{(2)}(q) + \chi_2^{(2)}(q)\;,  \label{eq:NN-L-even}\\
    Z_{N(\pi) N(0)}(q) &= \chi_1^{(2)}(q) + \chi_{-1}^{(2)}(q) \label{eq:NN-L-odd}\;.
\end{align}
For these boundary conditions, the symmetry algebra of the Hamiltonian is generated by the zero modes of $\aff{u}(1)_2$ (cf.\ \cref{eq:u1k-ladder}).
In particular, $W^\pm_0$ are additional conserved quantities, and we identify their lattice counterparts in \cref{sec:XX-obc}.
%%%%%%%%%%%%%%%%%%%%%%%%%%%%%%%%%%%%%%%%%%%%%%%%%%%%%%%%%%%%%%%%%
%%%%%%%%%%%%%%%%%%%%%%%%%%%%%%%%%%%%%%%%%%%%%%%%%%%%%%%%%%%%%%%%%
%%%%%%%%%%%%%%%%%%%%%%%%%%%%%%%%%%%%%%%%%%%%%%%%%%%%%%%%%%%%%%%%%

\subsection{Borel subalgebra of the \texorpdfstring{$\mathfrak{sl}_2$}{sl2} loop algebra} \label{sec:borel-review}
We now introduce the Borel subalgebra $\Bsl$ of the $\mathfrak{sl}_2$ loop algebra, which plays an important role in our construction. Our presentation of $\Bsl$ puts the raising and lowering operators on equal footing, whereas the standard presentation of $\Bsl$ treats them asymmetrically; see \cref{app:borel-standard} for the relation between the standard presentation and our symmetric presentation. In our symmetric (non-standard) presentation of $\Bsl$, the generators are
\begin{equation}\label{eq:abstract-loop-generators}
    \begin{aligned}
        e_{2n+1} &= e \otimes t^{2n+1}\;, \\
        f_{2n+1} &= f \otimes t^{2n+1}\;, \\
        h_{2n} &= h \otimes t^{2n}\;, \\
    \end{aligned}
\end{equation}
where $n \in \mathbb{Z}_{\geq 0}$, $t$ is the (formal) loop parameter, and $e,\,f,\,h$ are the standard $\mathfrak{sl}_2$ generators.
These generators are subject to the relations
\begin{align} \label{eq:abstract-loop-commutators}
    \begin{aligned}
        [e_{2n+1},f_{2m+1}] &= h_{2(n+m+1)} \;,\\
        [h_{2n},e_{2m+1}] &= 2 e_{2(n+m)+1}  \;, \\
        [h_{2n},f_{2m+1}] &= -2 f_{2(n+m)+1} \;, \\
    \end{aligned} 
\end{align}
while all other commutators vanish.
The relation between the above presentation \labelcref{eq:abstract-loop-commutators} of $\Bsl$ and the standard presentation is discussed in \cref{app:borel-standard}.

Finite-dimensional irreducible representations of $\Bsl$ are tensor products of evaluation representations $\mathrm{ev}_a$, for $a \in \mathbb{C}\setminus\{0\}$, up to tensoring with a one-dimensional representation \cite{Neher:2012equivariant}.
For now, consider the representations $\mathrm{ev}_a$ with $a \neq 0$.
This evaluation representation maps $t$ to the scalar $a$ and the $\mathfrak{sl}_2$ generators to a finite-dimensional $\mathfrak{sl}_2$ representation $\rho$:
\begin{equation}
    \begin{aligned}
        \mathrm{ev}_a(h_{2n}) &=  a^{2n} \rho(h)\;, \\
        \mathrm{ev}_a(e_{2n+1}) &=  a^{2n+1} \rho(e)\;, \\
        \mathrm{ev}_a(f_{2n+1}) &=  a^{2n+1} \rho(f)\;.
    \end{aligned}
\end{equation}
For this manuscript, we are primarily interested in tensor products of fundamental evaluation representations, where the $\mathfrak{sl}_2$ representation is the fundamental spin-$1/2$ representation.
The tensor product of $m$ fundamental evaluation representations is denoted by
\begin{equation}\label{eq:tensor-evaluation}
    \bigotimes_{i=1}^m V_1(a_i)\;,
\end{equation}
where $V_1(a_i)$ corresponds to the fundamental evaluation representation with evaluation parameter $a_i$.
The tensor product of evaluation representations \labelcref{eq:tensor-evaluation} is irreducible if the evaluation parameters are non-zero and $a_i^2\neq a_j^2$ for $i \neq j$ \cite{Chari:1986loop,Neher:2012equivariant}.
We note that the evaluation parameters $a_i$ and $-a_i$ give rise to isomorphic representations that are related by the following \emph{inner} automorphism of $\mathfrak{sl}_2$,
\begin{equation}
    \begin{aligned}
        e \mapsto - e\;, \quad f\mapsto -f\;, \quad h \mapsto h\;.
    \end{aligned}
\end{equation}
Consequently, the tensor product of $m$ fundamental evaluation representations \labelcref{eq:tensor-evaluation} forms an irreducible representation of dimension $2^m$ when all evaluation parameters are distinct in the sense of $a_i^2 \neq a_j^2$ for $i \neq j$.

The Borel subalgebra $\Bsl$ also has a family of one-dimensional representations $\rho_c$ parameterised by $c \in \mathbb{C}$.
These representations send all generators to $0$ except $h_0$, which acts as $c$; this is possible because $h_0$ does not appear on the right hand side of the commutation relations \labelcref{eq:abstract-loop-commutators} and corresponds to setting the loop parameter to $0$, $t=0$.
Tensoring an irreducible representation with $\rho_c$ preserves irreducibility, and shifts $h_0$.

We note that rescaling all evaluation parameters by a common factor, $a_i \mapsto \lambda a_i$, corresponds to the automorphism $t \mapsto \lambda t$ and therefore does not affect irreducibility.
In particular, such common factors drop out of ratios of evaluation parameters, which is relevant when comparing lattice and $\cft$ evaluation parameters (the former carry finite-size factors).

%%%%%%%%%%%%%%%%%%%%%%%%%%%%%%%%%%%%%%%%%%%%%%%%%%%%%%%%%%%%%%%%%
\section{Open boundaries} \label{sec:open-part}
In this section, we relate the $\obc$ $\XX$ model to the free boson $\bcft$ described in \cref{sec:cft-XX-model}.
We then focus on the $\XX$ model with no boundary magnetic fields and show that it possesses an extended symmetry algebra that realises $\Bsl$.

\subsection{\texorpdfstring{$\XX$}{XX} model with \texorpdfstring{$\obc$}{OBC}} \label{sec:XX-obc}
We consider the $\XX$ model on a chain with $L$ sites. 
The Hilbert space is $\bigotimes_{j=1}^L \mathbb{C}^2$.
In the following, $X_j$, $Y_j$ and $Z_j$ denote the standard Pauli matrices acting on site $j$, and as the identity on other sites.
The relation between arbitrary boundary magnetic fields in the $\XX$ model and the corresponding $\bcft$ partition function that describes the spectrum in the continuum scaling limit is known precisely \cite{BilsteinUlrich2000}.

The open boundary $\XX$ model with hermitian boundary fields is \cite{BilsteinUlrich2000}
\begin{equation}
    H_{\XX}^\obc = \sum_{j=1}^{L-1}\bigl(X_j X_{j+1} + Y_j Y_{j+1}\bigr) + \sqrt{2} (\alpha_X X_1 + \alpha_Y Y_1 + \alpha_Z Z_1 + \beta_X X_L + \beta_Y Y_L + \beta_Z Z_L)\;. \label{eq:Ham-OBC}
\end{equation}
We restrict ourselves to real boundary fields, $\alpha_{X/Y/Z}, \beta_{X/Y/Z} \in \mathbb{R}$.
We will now discuss two different types of boundary conditions, termed diagonal and non-diagonal, and explain how they relate to the CFT picture developed in \cref{sc:FreeBosonBCFT}.  
We discuss diagonal boundary conditions in detail because they are used for analytic calculations in \cref{sec:loop-obc}, and defer an in-depth discussion of non-diagonal boundary conditions to \cref{app:XX-non-diag}.
\paragraph{Diagonal (free) boundaries.}
For diagonal boundaries set $\alpha_{X/Y} = \beta_{X/Y} = 0$.
These boundary fields correspond to Neumann boundaries on both ends of the chain.\footnote{Compared to Ref.~\cite{BilsteinUlrich2000}, our conventions for a Dirichlet and Neumann boundary condition are inverted.
What Ref.~\cite{BilsteinUlrich2000} refers to as a Neumann (Dirichlet) boundary condition, we refer to as a Dirichlet (Neumann) boundary condition.} 
Ref.~\cite{BilsteinUlrich2000} found that
\begin{align}
    \frac{\Delta \Phi}{2 \pi} & = \frac{1}{2\pi} \arccos \left((-1)^{L+1} \frac{8 \alpha_Z \beta_Z - 4\alpha_Z^2 \beta_Z^2 + 2 \alpha_Z^2 +2 \beta_Z^2 -1}{(1+2 \alpha_Z^2)(1+2 \beta_Z^2)}\right)\;. \label{eq:Phi-shift}
\end{align}
For all values of $\alpha_Z$ and $\beta_Z$, the Hamiltonian \labelcref{eq:Ham-OBC} commutes with the magnetisation $Q_{\xM}^{\obc}$,
\begin{align}
    Q_{\xM}^{\obc} &= \frac{1}{2}\sum_{j=1}^L Z_j\;.
\end{align}
Before proceeding, let us briefly discuss the $(-1)^{L+1}$ factor that distinguishes $\Delta \Phi$ for even and odd chain lengths.
The insertion of a lattice site, going from $L$ odd to $L$ even or vice versa, corresponds to the insertion of a lattice translation symmetry defect.
A lattice translation symmetry defect flows to an $e^{\ii \pi (Q_{\cM} + Q_{\cW})}$ defect in the CFT \cite{Cheng:2022sgb}, and acts on a Neumann boundary state as $e^{\ii\pi (Q_{\cM} + Q_{\cW})} \ket{N(\Phi)} = \ket{N(\Phi + \pi)} $. 
This shift in $\Phi$ is accounted for in \cref{eq:Phi-shift} by the $(-1)^{L+1}$ factor and $\arccos(-x) = \pi - \arccos(x)$.
\medskip

Let us now specialise to $\alpha_Z = \beta_Z = 0$.
Using \cref{eq:Phi-shift} we find 
\begin{align}
    \frac{\Delta \Phi}{2\pi} =
    \begin{cases}
        \displaystyle 1/2 \, & L \text{ odd}\;; \\
        0\, & L \text{ even}\;.
    \end{cases}
\end{align}
The open boundary partition function is described by \cref{eq:NN-L-odd} for $L$ odd and \cref{eq:NN-L-even} for $L$ even; both of these partition functions arrange themselves into $\aff{u}(1)_2$ characters.

Moreover, for $\alpha_{Z/X/Y} = \beta_{Z/X/Y} = 0$, the open boundary Hamiltonian \labelcref{eq:Ham-OBC} has additional conserved operators, 
\begin{align}
  Q_{\xM}^{+,\obc} &= -\ii\sum_{j=1}^{L-1} (-1)^j \sigma_j^+ \sigma_{j+1}^+
  \quad\text{ and }\quad
  Q_{\xM}^{-,\obc} = (Q_{\xM}^{+,\obc})^\dagger\ \label{eq:Qm-ladder}\;,
\end{align}
where $\sigma_j^+ =(X_j  + \ii Y_j)/2$.
Clearly, $  Q_{\xM}^{\pm,\obc}$ changes the charge with respect to $ Q^\obc_{\xM}$ by $ \pm 2$, $[Q_{\xM}^\obc,Q_{\xM}^{\pm,\obc}] = \pm 2 Q_\xM^{\pm,\obc}$. Moreover, the local densities of $Q_{\xM}^{\pm,\obc}$ are identical to the densities of the Onsager generators $A_1^\pm$ given in \cite[Appendix E]{Miao:2021pyh}, see \cref{eq:Onsager-gens-xx}.
From this perspective, $\langle Q_\xM^\obc,\;Q_\xM^{+,\obc},\; Q_\xM^{-,\obc} \rangle_{\mathrm{Lie}}$ can be interpreted as `half' of the Onsager algebra.
This will be more apparent and discussed further in \cref{sec:ons-to-borel}.

\paragraph{Non-diagonal boundaries.} The explicit form of conserved charges with non-diagonal boundary fields does not play a role in the rest of this manuscript, so we detail their construction in \cref{app:XX-non-diag}. 
We summarise the main results in \cref{tab:obc-summary}.
Fix $\alpha_Z = \beta_Z = 0$.
These boundary fields correspond to Dirichlet boundaries on both ends of the chain.
When $L$ is odd, $\alpha_X = \pm 1/\sqrt{2}$ and $\beta_X = \pm 1/\sqrt{2}$, and arbitrary $\alpha_Y$ and $\beta_Y$, preserve an open boundary winding charge\footnote{The specific form of the winding charge depends on the boundary fields, see \cref{app:XX-non-diag}.} (all $\pm$ signs can be taken independently). 
When $\alpha_Y = \beta_Y = 0$, the corresponding partition functions arrange into $\aff{u}(1)_2$ characters.
We note that the presence of the conserved winding charge with these boundary conditions, $\alpha_Y = \beta_Y = 0$, and $L$ odd, was noted in Ref.~\cite{UlrichRittenberg2000}. When $L$ is even, $\alpha_X = \pm  1/\sqrt{2}$ and $\beta_Y = \pm 1/\sqrt{2}$, and arbitrary $\alpha_Y$ and $\beta_X$ preserve an $\obc$ winding charge (all $\pm$ signs can be taken independently). When $\alpha_Y = \beta_X = 0$, the corresponding partition functions arrange into $\aff{u}(1)_2$ characters.

For both $L$ odd and $L$ even, when the $\bcft$ preserves the winding charge and the partition function arranges into $\aff{u}(1)_2$ characters, there are additional conserved operators $Q_{\xW}^{\pm, \obc}$, whose specific form depends on the signs of the boundary fields and chain length (odd or even) -- see \cref{app:XX-non-diag}.
These ladder operators raise or lower the winding charge by $\pm 1$, $[Q_\xW^\obc, Q_\xW^{\pm,\obc}] = \pm Q_\xW^{\pm,\obc}$.
Analogous to the free boundary case, the algebra $\langle Q_\xW^\obc,\; Q_\xW^{+,\obc},\; Q_\xW^{-,\obc} \rangle_{\mathrm{Lie}}$ can be interpreted as `half' of the Onsager algebra, which will be discussed further in \cref{sec:ons-to-borel}.

An inspection of column four in \cref{tab:obc-summary}, exhibiting the partition function $Z_{\obc}$, shows that the same $\aff{u}(1)_2$ characters appear in the $L$ even model with free boundary conditions, $\chi_0^{(2)}$ and $\chi_2^{(2)}$, and the non-diagonal boundary condition model for $L$ odd -- the $L$ odd case only contains a single character, $\chi_0^{(2)}$ or $\chi_2^{(2)}$.
Similarly, in the free boundary condition $L$ odd model, the characters $\chi_{-1}^{(2)} + \chi_{1}^{(2)}$ describe the spectrum, whereas a single one of these characters describes the spectrum of the non-diagonal boundary condition model with $L$ even.
This is no accident.
As we detail in \cref{app:duality-perspective}, the non-diagonal models can be obtained from the diagonal models by a (modified) Kramers--Wannier transformation, generated by gauging the $\mathbb{Z}_2$ symmetry, generated by $ \eta:=\prod_{i=1}^L Z_i$, and then applying a unitary transformation.
The (modified) Kramers--Wannier duality transformation relates $Q_\xM^\obc$ ($Q_\xM^{\pm,\obc}$) on a chain with $L$ sites to $Q_\xW^\obc$ ($Q_\xW^{\pm,\obc})$ on a chain with $L-1$ sites.
The reduction of a single site corresponds to projecting onto $\mathbb{Z}_2$ symmetric or $\mathbb{Z}_2$ odd states in the chain of length $L$.
\bigskip

\begin{table}[t]
\centering
\renewcommand{\arraystretch}{1.3}
\begin{tabular}{c|c|c|c|c|c|c}
Boundary fields & $L$ & $\bcft$ boundary condition & $Z_{\obc}$ & $U(1)$ & Extra charges & $Q_{\xM/\xW}^\obc$ spectrum \\ \hline
$\alpha_{X/Y/Z}=\beta_{X/Y/Z}=0$ & even & $N(0)N(0)$     & $\chi_0^{(2)}+\chi_2^{(2)}$  & $Q_{\xM}^{\obc}$ & $Q_{\xM}^{\pm,\obc}$ & $\mathbb{Z}$ \\
$\alpha_{X/Y/Z}=\beta_{X/Y/Z}=0$ & odd  & $N(\pi)N(0)$   & $\chi_1^{(2)}+\chi_{-1}^{(2)}$ & $Q_{\xM}^{\obc}$ & $Q_{\xM}^{\pm,\obc}$ & $\mathbb{Z} + \frac{1}{2}$ \\ \hline
$\alpha_X=\beta_X=1/\sqrt2$        & odd  & $D(0)D(0)$     & $\chi_0^{(2)}$   & $Q_{\xW}^{\obc}$ & $Q_{\xW}^{\pm,\obc}$ & $\mathbb{Z}$ \\
$\alpha_X=-\beta_X=1/\sqrt2$       & odd  & $D(\pi)D(0)$   & $\chi_2^{(2)}$   & $Q_{\xW}^{\obc}$ & $Q_{\xW}^{\pm,\obc}$ & $\mathbb{Z}+\tfrac12$ \\
$\alpha_X=\beta_Y=1/\sqrt2$        & even & $D(\pi/2)D(0)$ & $\chi_1^{(2)}$   & $Q_{\xW}^{\obc}$ & $Q_{\xW}^{\pm,\obc}$ & $\mathbb{Z}+\tfrac14$ \\
$\alpha_X=-\beta_Y=1/\sqrt2$       & even & $D(-\pi/2)D(0)$& $\chi_{-1}^{(2)}$& $Q_{\xW}^{\obc}$ & $Q_{\xW}^{\pm,\obc}$ & $\mathbb{Z}-\tfrac14$ \\
\end{tabular}
\caption{Boundary fields of the open $\XX$ chain \labelcref{eq:Ham-OBC} for which the $\obc$ partition function arranges into $\aff{u}(1)_2$ characters. All unlisted fields vanish. In each case the chain preserves a $U(1)$ charge and the additional charged operators $Q^{\pm,\obc}$, the lattice counterparts of the zero modes $W_0^\pm$. For the non-diagonal cases, the remaining sign choices are related by fusing a $\mathbb{Z}_2^{\xM}$ defect to the boundary.}
\label{tab:obc-summary}
\end{table}

To summarise, we have found that for both diagonal and non-diagonal boundaries in the $\XX$ model, certain boundary magnetic fields preserve the $U(1)$ charge as well as additional charged operators.
When these charged operators are preserved, the $\obc$ partition function arranges itself into $\aff{u}(1)_2$ characters.
Moreover, the lattice operator charges match the $\cft$ charges; for the momentum charge this is\footnote{In the following two equations we abuse notation and use $W^\pm$ (which is a chiral operator) to denote the $\cft$ charged operators.
A more accurate notation would be using $W^\pm_{\cM/\cW}$, where $W^\pm_{\cM/\cW}$ are appropriate linear combinations of $W^\pm$ and $\overline{W}^\pm$.} 
\begin{equation}
    [Q_\xM^\obc, Q_\xM^{\pm, \obc}] = \pm 2 Q_\xM^{\pm, \obc}\ \longleftrightarrow\ [Q_\cM, W^\pm(z)] = \pm 2 W^\pm(z)\;,
\end{equation}
while for the winding charges we have
\begin{equation}
    [Q_\xW^\obc , Q_{\xW}^{\pm,\obc}] = \pm Q_\xW^{\pm,\obc}\ \longleftrightarrow\ [Q_\cW, W^\pm(z)] = \pm W^\pm(z)\;.
\end{equation}
This suggests that $Q_{\xM/\xW}^{\pm,\obc}$ are playing a similar role to the spin-$2$ $\cft$ fields $W^\pm(z)$.

%%%%%%%%%%%%%%%%%%%%%%%%%%%%%%%%%%%%%%%%%%%%%%%%%%%%%%%%%%%%%%%%%%%%%%%%%%%%%%%%%%%%%%%%
%%%%%%%%%%%%%%%%%%%%%%%%%%%%%%%%%%%%%%%%%%%%%%%%%%%%%%%%%%%%%%%%%%%%%%%%%%%%%%%%%%%%%%%%
%%%%%%%%%%%%%%%%%%%%%%%%%%%%%%%%%%%%%%%%%%%%%%%%%%%%%%%%%%%%%%%%%%%%%%%%%%%%%%%%%%%%%%%%
\subsection{Borel subalgebra of the open \texorpdfstring{$\XX$}{XX} chain} \label{sec:loop-obc}
We will now analyse, in detail, the extended symmetry with free boundary conditions, corresponding to $\alpha_{X/Y/Z} = \beta_{X/Y/Z}=0$.
Free boundary conditions allow a straightforward application of the Jordan--Wigner transformation to the magnetic charge $Q_\xM^\obc$, as well as the charged operators $Q_\xM^{\pm,\obc}$.\footnote{The Jordan--Wigner transformation can be used for non-diagonal boundary conditions by extending the Hilbert space \cite{1999JPhA...32..191B}, but we do not make use of this technique in this manuscript.}
This allows us to determine the algebra generated by $\langle Q_\xM^\obc,\; Q_\xM^{\pm,\obc} \rangle_{\mathrm{Lie}}$ in momentum space.
We note that similar expressions have appeared in the study of the symplectic fermion through the open boundary $\XX$ model with imaginary boundary fields \cite{Gainutdinov:2012qy} (see also \cite{Gainutdinov:2011ab}).
This is not surprising, given the close relation between the symplectic fermion and Dirac fermion \cite{Guruswamy:1996rk}.

Before proceeding, let us further clarify in what sense `half' of the Onsager algebra survives with $\obc$.
The momentum space form of the algebra $\langle Q_\xM^\obc,\; Q_\xM^{\pm,\obc}\rangle_{\mathrm{Lie}}$ obscures the relation with the (bulk densities of the $\pbc$) Onsager generators $\{A_m^0,\; A_m^\pm \mid m \in \mathbb{Z}$\} -- see \cref{eq:Onsager-gens-xx} for these generators in the $\XX$ model.
We determine the real-space formulation of the algebra $\langle Q_\xM^\obc,\; Q_\xM^{\pm,\obc} \rangle_{\mathrm{Lie}}$ in \cref{app:conserved-charges-open-xx} where boundary effects are made manifest.
We find that, up to boundary terms, this algebra admits a basis whose bulk densities are identical to the following subset of $\ons$ generators: $\{A_{2m}^0,\; A_{2m+1}^\pm \mid m \in \mathbb{Z}_{\geq 0 } \}$.
In this sense `half' of the Onsager algebra survives with open boundary conditions.
Moreover, we outline the relations between the $\mathfrak{sl}_2$ loop algebra, its Borel subalgebra $\Bsl$, the Onsager algebra $\ons$, and the subalgebra of $\ons$  in \cref{app:relationsalg}.

The $\obc$ Hamiltonian we study in this subsection is 
\begin{equation}
    H_{\XX}^{\obc} = \sum_{j=1}^{L-1}(X_j X_{j+1} + Y_j Y_{j+1})\;.
\label{eq:openXXHam}
\end{equation}
The Hamiltonian is diagonalised through the Jordan--Wigner transformation and a sine-Fourier transform.
Our conventions for the Jordan--Wigner transformation are
\begin{equation}
    c_j = \left(\prod_{i<j} Z_i\right) \sigma_j^-\;, \qquad c_j^\dagger = \left( \prod_{i<j} Z_i\right) \sigma_j^+\;,
\label{eq:JordanWigner}
\end{equation}
where $\sigma^\pm = (X \pm \ii Y)/2$.
Next, one performs the sine-Fourier transform \cite{Lieb:1961fr}
\begin{equation}
    c_j = \sqrt{\frac{2}{L+1}} \sum_{n=1}^L \sin(k_n j)\, a_{k_n}\;,
\end{equation}
where $k_n = \pi n/(L+1)$, resulting in the Hamiltonian
\begin{equation}
    H_{\XX}^{\obc} = -4 \sum_{n=1}^L \cos(k_n)\, a_{k_n}^\dagger a_{k_n}\;.
\end{equation}
We obtain a ground state by filling all the negative-energy states and it is written as 
\begin{equation}
    \ket{\Omega^\obc} = \prod_{n\leq \floor{L/2}} a_{k_n}^\dagger \ket{0}\;,
\end{equation}
where $\ket{0}$ is the fermion vacuum and $\floor{\cdot}$ is the floor function.
Applying the sine-Fourier transform to the extended symmetry operators \labelcref{eq:Qm-ladder} leads to
\begin{equation}
\begin{aligned}
    Q_{\xM}^{+,\obc} &=  -\ii \sum_{j=1}^{L-1}(-1)^j \sigma_j^+ \sigma_{j+1}^+ = \ii \sum_{n=1}^{\floor{L/2}} 2 \cos(k_n)\, a_{k_n}^\dagger a_{\pi - k_{n}}^\dagger\;, \\
    Q_{\xM}^{-,\obc} &= (Q_{\xM}^{+,\obc})^\dagger = \ii \sum_{n=1}^{\floor{L/2}} 2 \cos(k_n) \,a_{k_n} a_{\pi - k_n}\;.
\end{aligned}
\end{equation}
Similarly, the sine-Fourier transform of the $U(1)$ charge (magnetisation) leads to
\begin{equation}
    Q_{\xM}^{\obc} = \sum_{n=1}^{L}\left(a_{k_n}^\dagger a_{k_n} - \frac{1}{2}\right)\;.
\end{equation}

For reasons that will soon become clear, for $k_n < \pi/2$ we introduce the $\mathfrak{sl}_2$ operators
\begin{equation}
    \begin{aligned}
        e_{k_n} &= \ii a_{k_n}^\dagger a_{\pi - k_n}^\dagger \;, \\
        f_{k_n} &= \ii a_{k_n} a_{\pi - k_n}\;, \\
        h_{k_n} &= a_{k_n}^\dagger a_{k_n} + a_{\pi - k_n}^\dagger a_{\pi - k_n} - 1\;.
    \end{aligned}
\end{equation}
As the notation suggests, these satisfy the standard $\mathfrak{sl}_2$ commutation relations for coincident momenta and commute otherwise,
\begin{equation}
    \begin{aligned}
        [h_{k_n}, e_{k_m}]&= 2 \delta_{mn}   e_{k_n}\;,\\
        [h_{k_n}, f_{k_m}]&= -2 \delta_{mn}   f_{k_n}\;,\\
        [e_{k_n}, f_{k_m}]&= \delta_{mn}  h_{k_n}\;.
    \end{aligned}
\end{equation}
The algebra generated by repeated commutators of the magnetisation and raising and lowering operators, $\langle Q_{\xM}^{\pm,\obc},\, Q_{\xM}^\obc \rangle_{\rm{Lie}}$, is best described by introducing
\begin{equation} \label{eq:loop-obc-xx}
\begin{aligned}
    H_{2(m+1)} & := \sum_{n=1}^{\floor{L/2}} (2 \cos k_n)^{2(m+1)}  h_{k_n}\;, \\
    E_{2m+1} & := \sum_{n=1}^{\floor{L/2}} (2 \cos k_n)^{2m+1}  e_{k_n}\;, \\
    F_{2m+1} & := \sum_{n=1}^{\floor{L/2}} (2 \cos k_n)^{2m+1}  f_{k_n}\;,
\end{aligned}
\end{equation}
for $m \in \mathbb{Z}_{\geq 0}$ and defining $H_0 := Q_\xM^\obc$.
Note $E_1 = Q_{\xM}^{+,\obc}$, and $F_1 = Q_{\xM}^{-,\obc} $.
These operators satisfy the following commutation relations:
\begin{equation}
    [E_{2n+1},F_{2m+1}] = H_{2(m+n+1)}\;, \quad [H_{2m},E_{2n+1}] = 2 E_{2(m+n)+1}\;, \quad [H_{2m}, F_{2n+1}]= -2 F_{2(m+n)+1}\;.
\end{equation}
These relations define an algebra that realises the Borel subalgebra $\Bsl$ of the $\mathfrak{sl}_2$ loop algebra.

This Borel subalgebra is similar to previous loop-algebra symmetries in the $\XX$ chain.
In particular, Ref.~\cite{Deguchi:1999rq} showed that the $\XX$ model possesses the $\mathfrak{sl}_2$ loop algebra symmetry.
Their Jordan--Wigner transformed generators also pair momentum modes $(k, \pi - k)$, which is how our operators \labelcref{eq:loop-obc-xx} pair momenta.
Barring the fact that we currently work with $\obc$, whereas Ref.~\cite{Deguchi:1999rq} worked with $\pbc$, a primary distinction between our Borel subalgebra generators and their loop algebra generators is that their weights are of the form of $\cot((k+\pi/2)/2)$, whereas ours are $2 \cos(k)$.
The expansion of our weights around the Fermi point(s) gives the $\bcft$ evaluation parameters (\cref{sec:bcft-degen}) and can be identified with a subalgebra of the zero-mode algebra of $\aff{u}(1)_2$.
 Abstractly, this algebra can be written as $\Bsl = e \otimes t \mathbb{C}[t^2] \oplus h \otimes \mathbb{C}[t^2] \oplus f \otimes t \mathbb{C}[t^2]$, which is precisely the symmetric form of $\Bsl$ reviewed in \cref{sec:borel-review}.
 This algebra will frequently occur within this manuscript, and we will refer to it as $\Bsx^\xM$ for our current analysis of the $\obc$ $\XX$ model.\footnote{
 The notation $\Bsx^{\xM}$ is explained as follows: $\mathsf{this}$ ($\mathsf{mathsf}$) font is used to emphasise that this algebra occurs on the lattice, $\mathsf{B}$ indicates that the algebra realises the Borel subalgebra $\Bsl$, and the superscript emphasises that the $U(1)$ charge is the magnetisation.
 }

Using the representation theory reviewed in \cref{sec:borel-review}, let us determine the consequences of the Borel algebra symmetry $\Bsx^{\xM}$ in the $\obc$ $\XX$ model.
First, consider momenta $k_l \neq \pi/2$.
For each momentum $k_l<\pi/2$, we can construct four states: 
\begin{equation}\label{eq:lattice-4-states}
    \{\; \ket{\Omega^\obc}\;,\quad a_{\pi - k_l}^\dagger a_{k_l} \ket{\Omega^\obc}\;, \quad a_{\pi - k_l}^\dagger \ket{\Omega^\obc}\;, \quad a_{k_l} \ket{\Omega^\obc}\; \}\;. 
\end{equation}
These states admit an action of $\Bsx^{\xM}$: the first two are $\mathfrak{sl}_2$ singlets, while the last two states form a fundamental evaluation representation $V_1(\alpha_l)$, with evaluation parameter $\alpha_l = 2 \cos(k_l)$.

Acting with $\Bsx^\xM$ on the $m$-fermion state $a_{k_{l_1}}\cdots a_{k_{l_m}} \ket{\Omega^\obc}$, with $k_{l_i} \neq k_{l_j}$ and $k_{l_i},k_{l_j}<\pi/2$, generates a tensor product of $m$ fundamental evaluation representations, $\bigotimes_{i=1}^m V_1(\alpha_{l_i})$ with $\alpha_{l_i} = 2 \cos(k_{l_i})$. Recalling that $k_l = \pi l/(L+1)$, the evaluation parameters $\alpha_l$ are all distinct because $|2 \cos(k_l)|$ is injective on the interval $1 \leq l \leq \floor{L/2}$.
Therefore, this tensor product of $m$ fundamental evaluation representations will be irreducible with dimension $2^m$.
In summary, we find that the spectrum of the $\obc$ $\XX$ model arranges itself into irreducible multiplets of dimension $2^m$ because of the symmetry algebra $\Bsx^{\xM}$.

In our analysis, we have not considered the case when the momentum is $ k_l = \pi/2$, which occurs for $L$ odd and $l = (L+1)/2$. Consequently, the paired momenta, $\pi -k$ and $k$, degenerate into a single momentum.
The momentum $k=\pi/2$ contributes a zero-energy mode, resulting in a two-fold degenerate ground state $\{ \ket{\Omega^\obc},\;a_{\pi/2}^\dagger \ket{\Omega^\obc}\}$.
In our symmetric presentation of the Borel subalgebra, see \cref{sec:borel-review}, these two ground states transform in the one-dimensional representations $\rho_{\pm 1/2}$, respectively: all $E_{2m-1}$, $F_{2m-1}$ and $H_{2m}$ with $m \in \mathbb{Z}_{>0}$ act as $0$, and $H_0$ receives a contribution $\pm 1/2$ from this mode.

\paragraph{Low-energy limit.} The low-energy limit is described by performing a series expansion of the generators of $\Bsx^{\xM}$ around the Fermi point $ k = \pi/2$.
For $q_l>0$, we write $k_l = \pi/2 -q_l$ and find
\begin{equation}
    \begin{aligned}
        H_{2m}&\approx \sum_{q_l>0} (2 q_l)^{2m} \,h_{\pi/2 - q_l}\;,\\
        E_{2m+1}&\approx \sum_{q_l>0} (2 q_l)^{2m+1}\, e_{\pi/2 - q_l}\;,\\
        F_{2m+1}&\approx \sum_{q_l>0} (2 q_l)^{2m+1}\, f_{\pi/2 - q_l}\;.
    \end{aligned}
\end{equation}
In the low-energy limit, the evaluation parameters are $2 q_l$. 
In particular,
\begin{equation}
    k_l = \frac{\pi l}{L+1} = \frac{\pi}{2} - q_l
    \ \implies\ %
    q_l = \frac{\pi}{2} - \frac{\pi l}{L+1} = \frac{\pi}{L+1}\biggl(\frac{L+1}{2}-l\biggr)\;.
\end{equation}
Thus, we can write 
\begin{equation}
    q_l = \frac{\pi}{L+1} l'\;,
\end{equation}
where $(L+1)/2 - l = l' \in \mathbb{Z}$ for $L$ odd and $l' \in\mathbb{Z} + 1/2$ for $L$ even.
In particular, we note that the ratio of evaluation parameters removes the finite-size prefactor, 
\begin{equation}
    q_{l_1}/q_{l_2} = l_1'/l_2'\;.
\end{equation}
As we will see, these are precisely the ratios of evaluation parameters found in the $\bcft$ description in the subsequent section, \cref{sec:loop-cft}.

%%%%%%%%%%%%%%%%%%%%%%%%%%%%%%%%%%%%%%%%%%%%%%%%%%%%%%%%%%%%%%
%%%%%%%%%%%%%%%%%%%%%%%%%%%%%%%%%%%%%%%%%%%%%%%%%%%%%%%%%%%%%%
%%%%%%%%%%%%%%%%%%%%%%%%%%%%%%%%%%%%%%%%%%%%%%%%%%%%%%%%%%%%%%

%%%%%%%%%%%%%%%%%%%%%%%%%%%%%%%%%%%%%%%%%%%%%%%%%%%%%%%%%%%%%%
%%%%%%%%%%%%%%%%%%%%%%%%%%%%%%%%%%%%%%%%%%%%%%%%%%%%%%%%%%%%%%
%%%%%%%%%%%%%%%%%%%%%%%%%%%%%%%%%%%%%%%%%%%%%%%%%%%%%%%%%%%%%%

\subsection{Borel subalgebra symmetry in the \texorpdfstring{$\aff{u}(1)_2$}{u(1)2} \texorpdfstring{$\cft$}{CFT}} \label{sec:loop-cft}

In the previous section, we found that irreducible multiplets of dimension $2^n$ with free $\obc$ in the $\XX$ model are due to the presence of the Borel subalgebra symmetry $\Bsx^{\xM} $.
In this section, we will construct the continuum limit analogue of this algebra in the $\aff{u}(1)_2$ $\cft$, which will enforce irreducible multiplets of dimension $2^n$ in the $\aff{u}(1)_2$ $\cft$.
To our knowledge, this algebra has not been constructed in the Dirac fermion $\cft$,\footnote{The so-called Zhu algebra has been constructed for $\aff{u}(1)_k$ \cite{1996q.alg.....5032D}.
However, Zhu's algebra describes the action of the zero-modes of $\aff{u}(1)_k$ on the lowest energy states of irreducible representation of $\aff{u}(1)_k$.
We are interested in the zero-mode action of $\aff{u}(1)_2$ on all states in the spectrum.} although a similar algebra has been observed for the massive Dirac fermion \cite{LeClair:1993zj}.

Before constructing this algebra, we first note that degeneracies of $2^n$ in $\aff{u}(1)_2$ do not come as a surprise.
Indeed, it is well known that $\aff{u}(1)_2$ has a representation in terms of a complex (Dirac) fermion \cite{DiFrancesco:1997nk,Ginsparg:1988ui}.
Consequently, there are fermionic realisations of the $\aff{u}(1)_2$ characters, whose form makes manifest $2^n$ degeneracies.
However, character formulas do not indicate whether degeneracies are accidental or occur due to states forming irreducible representations of some symmetry.
We will provide an algebraic origin of the $2^n$ degeneracies in a way that is useful for comparison with the $\XX$ model.

\paragraph{Chiral algebra preliminaries and degeneracies.}
We will let $\psi^\pm(z)$ denote a chiral, complex fermion ($(\psi^+)^\dagger = \psi^-$) with mode expansion 
\begin{align}
    \psi^\pm(z) = \sum_{n} \psi_n^\pm \,z^{-n - 1/2}\;,
\end{align}
where $n$ is an integer or a half-integer for Ramond or Neveu--Schwarz boundary conditions, respectively, and $z$ is the coordinate on the complex plane.
The standard operator product expansion, $\psi^+(z)\psi^-(w) \sim 1/(z-w)$ leads to the non-trivial anti-commutator $ \{\psi_n^+,\psi_{m}^-\} = \delta_{n+m,0}$, while all other anti-commutators vanish. Similarly, we have $(\psi^+_n)^\dagger = \psi^-_{-n}$.

The spin-$2$ currents in $\aff{u}(1)_2$ can be realised in terms of the complex fermion as\footnote{The chiral algebra $\aff{u}(1)_2$ is generated by the spin-1 current $J(z)$ and spin-2 fields $W^\pm(z)$.
Strictly speaking, expressing the spin-2 fields $W^\pm(z)$ in terms of the Dirac fermion \labelcref{eq:zero-mode-plane} requires the  extension of the chiral algebra by the spin-1/2 fields $\psi^\pm(z)$ -- see Ref.~\cite{Mathieu:2006gw} for related discussions of this in the $\aff{su}(2)_k$ Wess-Zumino-Witten model.}
\begin{align}
    W^\pm(z) =\; : \partial_z\psi^\pm \psi^\pm:(z)\;. \label{eq:zero-mode-plane}
\end{align}
This expression is found by using the bosonisation identity $\psi^\pm(z) \sim e^{ \pm \ii \varphi(z)}$ \cite{EggertAffleck1995,Giamarchi:2003ooa}.
The vertex operator OPE then implies 
\begin{equation}
    \psi^\pm(z) \psi^\pm(w) \sim (z-w)e^{ \pm \ii (\varphi(z) +\varphi(w))}\;,
\end{equation}
and taking the derivative leads to \cref{eq:zero-mode-plane}.

We will denote the zero mode of $W^\pm(z)$ by $W^\pm_0$,
\begin{equation}
    W^\pm _0 = \oint \frac{\dd z}{2\pi \ii}\, z W^\pm(z)\;.
\end{equation}
Using standard techniques, we find that 
\begin{equation}
    W^\pm_0 =  \sum_{n>0} (2n) \psi^\pm_{-n} \psi^\pm_{n}\;.
\end{equation}

For further analysis, it will be useful to introduce the $\mathfrak{sl}_2$ operators for $n>0 $: 
\begin{equation}
\begin{aligned}
    \ee_n &=  \psi^+_{-n} \psi^+_{n}\;, \\
    \ff_n &=  \psi^-_{-n} \psi^-_{n}\;, \\ 
    \hh_n &= \psi_{-n}^+ \psi_n^- - \psi_{-n}^- \psi_n^+ \;.
\end{aligned}
\end{equation}
As the notation suggests, these satisfy the standard $\mathfrak{sl}_2$ relations for coincident $n,m > 0$, and commute otherwise:\footnote{When $n=0$, $\ee_0 = \ff_0 = 0$, but $\hh_0 \neq 0$.}
\begin{equation}
    \begin{aligned}
        [\ee_n,\ff_m] &= \delta_{mn}\hh_n\;, \\
        [\hh_n,\ee_m] &= 2\delta_{mn} \ee_n\;, \\
        [\hh_n, \ff_m] &= -2\delta_{mn} \ff_n\;.
    \end{aligned}
\end{equation}
We now introduce the following operators:
\begin{equation} \label{eq:sl2-loop-fermion}
\begin{aligned}
    E_{2n-1} &= \sum_{m>0} (2m)^{2n-1} \ee_m\;, \\
    F_{2n-1} &= \sum_{m>0} (2m)^{2n-1} \ff_m\;, \\
    H_{2n} &= \sum_{m>0} (2m)^{2n} \hh_m \;,
\end{aligned}
\end{equation}
where $n \in \mathbb{Z}_{> 0}$, and we define 
\begin{equation}
    H_0:= Q = \sum_m :\psi_{-m}^+ \psi_m^-:\;,
\end{equation}
where $:\;\cdot\;:$ denotes normal ordering.\footnote{In particular, in the Ramond sector $:\psi_0^+ \psi_0^-: = \psi_0^+ \psi_0^- - 1/2$, giving the correct $U(1)$ charge.}
These operators generate a subalgebra of the $\mathfrak{sl}_2$ loop algebra $L(\mathfrak{sl}_2)$,
\begin{equation}
    \begin{aligned}
        [E_{2n+1},F_{2m+1}] &= H_{2(n+m+1)}\;, \\
        [H_{2n},E_{2m+1}] &= 2E_{2(n+m)+1}\;, \\
        [H_{2n},F_{2m+1}] &= -2 F_{2(n+m)+1}\;.
    \end{aligned}
\end{equation}
Note that $E_1 = W_0^+$, $F_1= W_0^-$ and $H_0= Q$ is the chiral $U(1)$ charge (by definition).
Moreover, the operators in \cref{eq:sl2-loop-fermion} are generated by $\langle E_1=W_0^+, F_1=W_0^-, H_0 = Q \rangle_{\mathrm{Lie}}$.
Let us denote this algebra as $\Bs\simeq \Bsl = (e \oplus f) \otimes t \mathbb{C}[t^2] \oplus h \otimes \mathbb{C}[t^2]$, which is isomorphic to the Borel subalgebra $\Bsl$ of $L(\mathfrak{sl}_2)$.

We now describe the representation theory of $\Bs$, and how it leads to $2^n$ degeneracies, for $n\in\mathbb{Z}_{\geq 0}$.
The discussion below is analogous to the discussion for $\obc$ degeneracies in the $\XX$ model, see around \cref{eq:lattice-4-states}. 
For each fermion mode $r>0$, we can construct four states:
\begin{align}
    \mathcal{H}_r = \{\;\ket{0}, \quad \psi_{-r}^+ \psi_{-r}^- \ket{0}, \quad \psi_{-r}^+ \ket{0}, \quad \psi_{-r}^- \ket{0} \;\}\;.
\end{align}
It is straightforward to check that $\ket{0}$ and $\psi_{-r}^+ \psi_{-r}^-\ket{0}$ are $\mathfrak{sl}_2$ singlets, whereas $\{ \psi_{-r}^+\ket{0},\, \psi_{-r}^-\ket{0}\}$ forms an $\mathfrak{sl}_2$ doublet.
However, the doublet also admits a non-trivial action of $\{H_{2n}, \, E_{2n+1}, \, F_{2n+1} \mid n \in \mathbb{Z}_{\geq 0}\}$, and forms a fundamental evaluation representation $V_1(a_r)$ with evaluation parameter $a_r = 2r$.
The action of these generators differs for each $r>0$.

Now consider an $n$-fermion state with mode indices (frequencies) in the set $R =\{r_1,r_2,\dots,r_n\}$ where all $r_i >0$ and $r_i \neq r_j$ for $i\neq j$.
The $n$-particle states can be written as
\begin{align}\label{eq:example-dirac-tensorproduct}
    \mathcal{H}_R = \mathrm{span}\Big\{ \prod_{i=1}^n \psi_{-r_i}^{\varepsilon(i)} \ket{0} \;\;\Big\vert\;\; \varepsilon(i) = \pm, \; r_i \in R \Big\}\;.
\end{align}
Each fermion $\psi_{-r_i}^\pm$ transforms in the fundamental evaluation representation with evaluation parameter $a_{r_i} = 2 r_i$.
This immediately implies that the states \labelcref{eq:example-dirac-tensorproduct} form a tensor product of fundamental evaluation representations,
\begin{align}
    \mathcal{H}_R = \bigotimes_{i=1}^n V_1(a_{r_i})\;.
\end{align}
Recalling the discussion \cref{sec:borel-review}, it is a standard result that a tensor product of evaluation representations is irreducible if all evaluation parameters are distinct.
Since $r_i \neq r_j$ for $i\neq j$, the above representation is irreducible and its dimension is $2^n$.

Finally, the mode pairs $(r,-r)$ degenerate to the same mode when $r=0$.
The mode $r=0$ corresponds to the Ramond ground state.
When $\Bs$ acts on the Ramond groundstate, all operators are mapped to zero, except for $H_0$ which acts as $\pm 1/2$.
Thus, the Ramond ground states correspond to the one-dimensional representations $\rho_{\pm 1/2}$ reviewed in \cref{sec:borel-review}.

In summary, we have shown that a subalgebra of the zero-mode algebra of $\aff{u}(1)_2$, denoted by $\Bs$, is isomorphic to the Borel subalgebra of $L(\mathfrak{sl}_2)$.
Consequently, finite-dimensional irreducible representations correspond to tensor products of (fundamental) evaluation representations and one-dimensional representations; for the case at hand, all the evaluation parameters are distinct, resulting in irreducible multiplets of dimension $2^n$.

\subsection{\texorpdfstring{$\bcft$}{BCFT} degeneracies} \label{sec:bcft-degen}
To compare the $\cft$ analysis with the open chain, we map a strip of width $\ell$ with coordinate $w = \tau + \ii \sigma$ with $\sigma \in [0,\ell]$, to the upper half plane by $z = e^{\pi w/\ell}$.
Using Cardy's doubling trick \cite{Cardy:1984bb}, the boundary charges are 
\begin{equation}
    \frac{1}{2\pi} \int_0^\ell d\sigma\, \bigl(W^\pm(w) + \Omega \overline{W}^\pm(\bar{w})\bigr) = \frac{\pi}{\ell} W_0^\pm\;.
\end{equation}
Hence all evaluation parameters are scaled by $\pi/\ell$, which drops out of their ratios (see \cref{sec:borel-review}).

The spectrum of a $\bcft$ is generated by a single copy of the chiral algebra because of the gluing conditions.
For boundary conditions that preserve a single copy of $\aff{u}(1)_2$, the previous analysis, see \cref{sec:loop-cft}, shows that the zero modes will generate a single copy of $\Bsl$.
Moreover, all representations that occur are irreducible because they are tensor products of fundamental evaluation representations $V_1(a_{r})$ with distinct evaluation parameters, $a_{r} = 2 r$.

\paragraph{Comparison with the open chain.} Near the Fermi point of the free $\obc$ chain, we found the evaluation parameters to be $\frac{\pi}{L+1} 2 l'$ with $l' = (L+1)/2 - l$ for $1 \leq l \leq \floor{L/2}$.
The lattice evaluation parameters coincide with the $\bcft$ evaluation parameters with the identification $l' = r$ and $\ell = L+1$.
For $L$ even, $l'$ is a half-integer and we are in the Neveu--Schwarz sector; for $L$ odd, $l'$ is an integer and we are in the Ramond sector.
In the Ramond sector, the fermion zero mode $\psi_0^\pm$ corresponds to the lattice mode at $k = \pi/2$.
These contribute the one-dimensional representations $\rho_{\pm 1/2}$; see \cref{sec:borel-review}.

%%%%%%%%%%%%%%%%%%%%%%%%%%%%%%%%%%%%%%%%%%%%%%%%%%%%%%%%%%%%%%%%%
\section{Periodic boundaries} \label{sec:periodic-part}
We now discuss the case of $\pbc$ in the $\XX$ model, and the corresponding bulk $\cft$ description.
The bulk $\cft$ has no gluing conditions, and we must now deal with the chiral and anti-chiral algebras $\aff{u}(1)_2 \times \overline{\aff{u}(1)}_2$.
We re-write the bulk zero-mode algebra in terms of a momentum and winding Borel subalgebra, $\Bs^\cM$ and $\Bs^\cW$, respectively, and construct their lattice counterparts $\Bsx^\xM$ and $\Bsx^\xW$ inside the Onsager algebra. 
%%%%%%%%%%%%%%%%
\subsection{Bulk degeneracies in \texorpdfstring{$\aff{u}(1)_2$}{u(1)2} \texorpdfstring{$\cft$}{CFT}} \label{sec:cft-bulk-degen}

The degeneracies in the bulk $\cft$ are more subtle than in the $\bcft$ because there are both chiral and anti-chiral algebras, $\aff{u}(1)_2 \times \overline{\aff{u}(1)}_2$.
The zero modes of these algebras contain commuting chiral and anti-chiral Borel algebras, $\Bs \oplus \overline{\Bs}$, with $\Bs \simeq \overline{\Bs} \simeq \Bsl$.
From the perspective of these two commuting Borel algebras, $\Bs \oplus \overline{\Bs}$, degeneracies for a fixed energy are of dimension $2^{n + \overline{n}}$, where $n$ ($\overline{n}$) indicates the number of (anti-)chiral fermion modes.

For comparison with the $\XX$ model with $\pbc$, we will need to rephrase some of the above statements.
This is because the (anti-)chiral $U(1)$ charges are not available on the lattice: only the integer-quantised momentum and winding charges are exact $U(1)$ symmetries for a finite chain.
Therefore, we require a change of basis that maps the two commuting Borel algebras $\Bs \oplus \overline{\Bs}$ into algebras that emphasise the momentum and winding $U(1)$ charges.

First, we recall from~\cref{eq:cft-charges} how the momentum and winding charges are expressed in terms of the (anti-)chiral $U(1)$ charges:
\begin{equation}
    \begin{aligned}
        Q_{\cM} &=  H_0 + \overline{H}_0\;, \\
        Q_{\cW} &=  \frac{1}{2}(H_0 - \overline{H}_0)\;.
    \end{aligned}
\end{equation}
We now introduce
\begin{equation} \label{eq:CFT-loop-momentum-winding}
    \begin{aligned}
        H_0^{\cM} &= H_0 + \overline{H}_0\;, \quad E_1^{\cM} &= E_1 + \overline E_1\;, \quad F_1^{\cM} &= F_1 + \overline F_1\;, \\
        H_0^{\cW} &= H_0 - \overline H_0\;, \quad E_1^{\cW} &= E_1 - \overline F_1\;, \quad F_1^{\cW} &= F_1 - \overline E_1\;.
    \end{aligned}
\end{equation}
Note that $Q_{\cM} = H_0^{\cM}$, while $2 Q_{\cW} = H_0^{\cW}$.
This normalisation is chosen for easier comparison with the lattice generators in the following subsection.
We note that the winding operators, $\{H_0^\cW,\; E_1^\cW,\; F_1^\cW\}$, are obtained from the momentum operators, $\{H_0^\cM,\; E_1^\cM,\; F_1^\cM\}$, by applying the Chevalley involution on the anti-chiral sector.\footnote{The Chevalley involution acts by $\overline{H} \mapsto - \overline{H}$, $\overline E \mapsto - \overline{F}$ and $\overline F \mapsto -\overline{E}$.
Note, that $\overline{H} \mapsto -\overline{H}$ is how $T$-duality is described within the free boson $\cft$ \cite{Fuchs:2007tx}, mapping the diagonal modular invariant to the charge-conjugate invariant, or vice versa.}
Let us denote these algebras by $\Bs^{\cM/\cW} = \langle H_0^{\cM/\cW},\, E_1^{\cM/\cW},\, F_1^{\cM/\cW} \rangle_{\rm{Lie}} \simeq \Bsl$.

Unlike in the $\bcft$, an individual algebra, $\Bs^{\cM}$ or $\Bs^{\cW}$, does not enforce irreducible multiplets of dimension $2^n$, for $n$ a non-negative integer.
This is because $\Bs^\cM$ and $\Bs^\cW$ do not distinguish between chiral and anti-chiral fermions with the same modes $r$, which have coincident evaluation parameters and the corresponding tensor product of fundamental evaluation representations is reducible.
If, however, we consider the algebra generated by both $\Bs^{\cM}$ and $\Bs^{\cW}$, $\langle\Bs^{\cM}, \Bs^{\cW}\rangle_{\rm Lie}$, irreducible multiplets of dimension $2^n$ are recovered.
This is because $\Bs^{\cM}$ and $\Bs^{\cW}$ do not commute; consequently, appropriate linear combinations of commutators and generators recover the chiral and anti-chiral zero mode algebras
\begin{equation}
    \langle \Bs^{\cM},\; \Bs^{\cW}\rangle_{\rm Lie} \simeq \Bs \oplus \overline{\Bs}\;,
\end{equation}
resulting in irreducible multiplets of dimension $2^n$.

Let us clarify the above with an example.
Consider the following four states of conformal weight $h + \overline{h} = 1$ in the bulk $\cft$,
\begin{equation}\label{eq:cft-degen-example}
\bigl\{\;\psi_{-1/2}^{\pm} \overline{\psi}_{-1/2}^{\pm}\ket{0}\;\bigr\},
\end{equation}
where both $\pm$ can be taken independently.
These states \labelcref{eq:cft-degen-example} correspond to an irreducible $2^2 = 4$-dimensional representation of the two commuting zero-mode algebras, $\Bs \oplus \overline{\Bs}$, and the evaluation parameters are read off from the mode indices to be $1$.
From the perspective of ${\Bs}^{\cM}$ or ${\Bs}^{\cW}$, the four-dimensional representation is reducible into a triplet and a singlet, $\mathbf{3} \oplus \mathbf{1}$.
For $\Bs^{\cM}$, this is especially clear because it only sees the `diagonal' evaluation parameters.
Explicitly, with respect to $\Bs^{\cM}$, the four states \labelcref{eq:cft-degen-example} decompose into a triplet
\begin{equation}
    \bigl\{\; \psi^{+}_{-1/2} \overline{\psi}^{+}_{-1/2}\ket{0}\;,\;
    \psi^{-}_{-1/2} \overline{\psi}^{-}_{-1/2}\ket{0}\;,\;
    (\psi^{+}_{-1/2} \overline{\psi}^{-}_{-1/2} + \psi^{-}_{-1/2}\overline{\psi}^{+}_{-1/2}) \ket{0}\;
    \bigr\}\;,
\end{equation}
and a singlet
\begin{equation}
    \bigl\{\;
    (\psi^{+}_{-1/2} \overline{\psi}^{-}_{-1/2} - \psi^{-}_{-1/2}\overline{\psi}^{+}_{-1/2}) \ket{0}\;
    \bigr\}\;.
\end{equation}
From the perspective of $\Bs^{\cW}$, the four states \labelcref{eq:cft-degen-example} also decompose into a triplet and a singlet.
However, this decomposition is different from the decomposition with respect to $\Bs^{\cM}$, which leads to the four states \labelcref{eq:cft-degen-example} forming an irreducible $4$-dimensional representation under the combined algebra $\langle \Bs^{\cM},\; \Bs^{\cW}\rangle_{\rm Lie} \simeq \Bs \oplus \overline{\Bs}$.

%%%%%%%%%%%%%%%%%%%%%%%%%%%%%%%%%%%%%%%%%%%%%%%%
%%%%%%%%%%%%%%%%%%%%%%%%%%%%%%%%%%%%%%%%%%%%%%%%
%%%%%%%%%%%%%%%%%%%%%%%%%%%%%%%%%%%%%%%%%%%%%%%%

\subsection{Borel subalgebras in the Onsager algebra} \label{sec:ons-to-borel}
We will now construct the lattice realisations of the algebras $\Bs^{\cM/\cW}$, denoted by $\Bsx^{\xM/\xW}$.
As alluded to throughout the manuscript, a key role is played by the Onsager algebra, denoted by $\ons$ (reviewed in \cref{sec:Onsager}).
Our strategy is to first construct $\Bsx^{\xM}$ and then use the (duality) automorphism of $\ons$ that interchanges the momentum and winding charges.
Applying this automorphism to $\Bsx^{\xM}$ will result in $\Bsx^{\xW}$.
For the $\XX$ model with $\pbc$, we will only consider the case where the number of lattice sites $L$ is even, so that the $T$-duality symmetry relating the momentum and winding charge exists.
\paragraph{Momentum algebra.}
For $n \in \mathbb{Z}_{\geq 0}$, using the Onsager generators \labelcref{eq:Onsager-relations} we define
\begin{equation} \label{eq:Onsager-Loop}
    \begin{aligned}
        H_{2n} &= \frac{1}{2} \sum_{r=-n}^n (-1)^r \binom{2n }{n-r} A_{2r}^0\;,\\
        E_{2n+1} &= \sum_{l=0}^n (-1)^l \binom{2n+1}{n-l} A_{2l +1}^+\;,\\
        F_{2n+1} &= \sum_{l=0}^n (-1)^l \binom{2n+1}{n-l} A_{2l +1}^-\;,
    \end{aligned}
\end{equation}
where $\binom{k}{l}$ is the binomial coefficient.
An explicit computation leads to the following commutators:
\begin{equation}
    \begin{aligned}
        [E_{2n+1},F_{2m+1}] &= H_{2(n+m+1)}\;, \quad [H_{2n}, E_{2m+1}] = 2 E_{2(m+n)+1}\;, \quad [H_{2n}, F_{2m+1}] = - 2 F_{2(n+m)+1}\;.
    \end{aligned}
\end{equation}
We emphasise that this algebra is generated by $\langle H_0, E_1, F_1 \rangle_{\rm{Lie}}$ and that $H_0$ is proportional to the momentum charge in the $\XX$ model.
We note that $H_0 = \frac{1}{2} A_0^0 = Q_{\xM}^{\pbc}$, $E_1 = A_1^+$, and $F_1 = A_1^-$, and that higher generators are obtained by repeated commutators of $E_1$, $F_1$ and $H_0$.
For instance, $H_2 = [A_1^+,A_1^-] = A_0^0  - A_2^0$, which can be read off from \cref{eq:Onsager-relations} or \cref{eq:Onsager-Loop}.

\paragraph{Winding algebra.} The winding algebra $\Bsx^{\xW}$ is constructed by applying the duality automorphism of $\ons$ to $\Bsx^{\xM}$; this automorphism is referred to as non-invertible $T$-duality in Ref.~\cite{Pace:2024oys}, see Refs.~\cite{Vernier:2026kxf,Argurio:2024ewp,Thorngren:2021yso} for related discussions of this automorphism on the lattice and in the continuum.
Applying this automorphism to $\Bsx^{\xM}$ amounts to substituting
\begin{equation} \label{eq:Onsager-duality-map}
    \begin{aligned}
        A_{m}^0 &\mapsto B_m^0:=\frac{1}{2}(A_{1-m} + A_{1+m})\;, \\
        A_{m}^\pm &\mapsto B_m^\pm := \frac{1}{4}(A_{1+m} - A_{1-m}) \pm \frac{1}{2} (A_m^+ - A_m^-)\;,
    \end{aligned}
\end{equation}
where $A_m = A_m^0  + A_m^+ + A_m^-$.
For instance, $B_0^0 = A_1 = 4 Q_\xW^\pbc$.
Since this is an automorphism of $\ons$, the commutation relations are preserved, so the resulting algebra is isomorphic to the Borel subalgebra of the $\mathfrak{sl}_2$ loop algebra.
We will denote this algebra as $\Bsx^{\xW}$ because, after the automorphism, $H_0$ is proportional to the winding charge.

\paragraph{Relation to the open chain.} In \cref{sec:XX-obc}, we showed that the free $\obc$ chain has a symmetry algebra $\langle Q_\xM^\obc,\; Q_{\xM}^{\pm,\obc} \rangle_{\mathrm{Lie}}$, and certain non-diagonal boundary conditions have an extended symmetry algebra $\langle Q_\xW^\obc,\; Q_\xW^{\pm,\obc} \rangle_{\mathrm{Lie}}$.
Up to boundary terms, we have the equalities
\begin{equation}
\begin{aligned}
    Q_{\xM}^\obc &= \frac{1}{2}A_0^0\;, \qquad
    Q_{\xM}^{\pm,\obc} = A_1^\pm\;, \\
    Q_{\xW}^\obc &= \frac{1}{4} B_0^0\;, \qquad
    Q_\xW^{\pm,\obc} = B_1^\pm\;.
\end{aligned}
\end{equation}
\subsection{Borel subalgebras in the \texorpdfstring{$\XX$}{XX} model} \label{sec:pbc-realisation}
We will now work with the $\XX$ model with $\pbc$ on a chain of even length $L$.
To be explicit, $\pbc$ means that the Pauli matrices satisfy $X_{i+L} = X_i$, $Y_{i+L} = Y_i$, and $Z_{i+L} = Z_i$.
We use the same Jordan--Wigner conventions as in \cref{sec:loop-obc}.
The Fourier-transformed fermion operators are denoted by $a_k$ and are related to the real-space fermion operators by
\begin{equation}
    \begin{aligned}
        c_j &= \frac{1}{\sqrt{L}} \sum_k e^{ \ii k j} a_k\;,\\
        c_j^\dagger &= \frac{1}{\sqrt{L}} \sum_k e^{ -\ii k j} a_k^\dagger\;.
    \end{aligned}
\end{equation}
Due to $\pbc$, the momentum is quantised as $ k = 2\pi l/L$ where $l$ is an integer or a half-integer, depending on the boundary conditions of the Jordan--Wigner fermions and chain length.
Unless stated otherwise, momentum sums will be over the first Brillouin zone.
The Fourier transformed Hamiltonian is 
\begin{equation}
    H_\XX^\pbc = \sum_{j=1}^L (X_j X_{j+1} + Y_j Y_{j+1}) = -4 \sum_k \cos(k)\,a_k^\dagger a_k\;.
\end{equation}
The $\XX$ model groundstate $\ket{\Omega^\pbc}$ is defined by filling all negative-energy modes,
\begin{equation}
    \ket{\Omega^\pbc} = \prod_{|k|<\pi/2} a_k^\dagger \ket{0}\;,
\end{equation}
where $\ket{0}$ is the fermionic vacuum.

\paragraph{Momentum Algebra.} The Onsager generators $\{A_m^0, A_m^\pm \mid m \in \mathbb{Z} \}$ are given in \cref{eq:Onsager-gens-xx}.
Expressing these in terms of momentum-space fermions leads to 
\begin{equation}
    \begin{aligned}
        A_m^- &= \ii \sum_k \sin(m x_k)\, a_k a_{\pi -k}\;,\\
        A_m^+ &= \ii \sum_k \sin(m x_k)\, a_k^\dagger a_{\pi -k}^\dagger\;,\\
        A_m^0 &=  \sum_k \cos(m x_k)\bigl[2 a_k^\dagger a_{k} -1\bigr] \;,
    \end{aligned}
\end{equation}
with $x_k = k - \pi/2$.
Substituting these terms into \cref{eq:Onsager-Loop} leads to the following expressions:
\begin{equation}
\begin{aligned}
    H_{2n}^\xM &= \sum_k (2 \cos k)^{2n}\, \left(a_k^\dagger a_k - \frac{1}{2}\right)\;, \\
    E_{2n+1}^\xM &=  \frac{- \ii}{2} \sum_k (2 \cos k)^{2n+1}\, a_k^\dagger a_{\pi -k}^\dagger\;, \\
    F_{2n+1}^\xM &=  \frac{- \ii}{2} \sum_k (2 \cos k)^{2n+1}\, a_k a_{\pi -k}\;.
\end{aligned}
\end{equation}
To prepare for the $\cft$ comparison, we find it useful to work with a reduced Brillouin zone, $K = (-\pi/2, \pi/2)$, so that $E_{2n+1}$ and $F_{2n+1}$ do not double-count momenta:
\begin{equation} \label{eq:xx-loop-momentum}
    \begin{aligned}
        H_{2n}^\xM &= \sum_{k\in K} (2 \cos k)^{2n}\, h_k^{\xM}\; \text{ for } n\neq 0, \\
        E_{2n+1}^\xM &= \sum_{k \in K} (2 \cos k)^{2n+1}\, e_k^{\xM}\;,\\
        F_{2n+1}^\xM &= \sum_{k \in K} (2 \cos k)^{2n+1}\, f_k^{\xM}\;,
    \end{aligned}
\end{equation}
where we have introduced the $\mathfrak{sl}_2$ operators
\begin{equation}
    \begin{aligned}
        e_k^{\xM} = - \ii a_k^\dagger a_{\pi -k}^\dagger\;, \quad f_k^{\xM} = -\ii a_k a_{\pi -k}\;, \quad h_k^\xM = n_k + n_{\pi -k } - 1\;, 
        \end{aligned}
\end{equation}
which satisfy the standard relations
\begin{equation}
\begin{aligned}
        [e_k^\xM,f_k^\xM] = h_k^\xM\;, \quad [h_k^\xM, e_k^\xM] = 2 e_k^\xM\;, \quad [h_k^\xM, f_k^\xM] = - 2 f_k^\xM\;,
    \end{aligned}
\end{equation}
where $n_k = a_k^\dagger a_k$ is the number operator.
We further define
\begin{equation} \label{eq:H0-fixed}
    H_0^\xM:= \frac{1}{2}A_0^0=\sum_k\left(a_k^\dagger a_k - \frac{1}{2}\right)\;,
\end{equation}
and note that the sum is over the first Brillouin zone, rather than $K$. As the notation suggests, the algebra generated by $\{H_{2n}^\xM,\; E_{2n+1}^\xM,\; F_{2n+1}^\xM \mid n\in \mathbb{Z}_{\geq 0} \}$ realises $\Bsl$, see \cref{sec:borel-review}, and is denoted by $\Bsx^\xM$.

For momenta $k = \pm \pi/2$,\footnote{The lattice momentum is $k = 2\pi l/L$.
When $L \equiv 0 \pmod 4$, these momenta are allowed for $l$ an integer, whereas they are allowed for $l$ a half-integer when $L \equiv 2 \pmod 4$.} the paired momenta $(k,\pi-k)$ degenerate into a single momentum; consequently, all generators except $H_0$ act trivially on these modes, $H_{2(n+1)} = E_{2n+1} = F_{2n+1} = 0$ for $n \geq 0$, and $H_0$ acts as $\pm 1/2$, depending on whether the mode is filled ($+$) or empty ($-$).

\paragraph{Winding algebra.} Similar to the momentum algebra, the Jordan--Wigner transformation can be used to express $\Bsx^{\xW}$ in terms of free fermions.
Applying the duality map \labelcref{eq:Onsager-duality-map} and performing the Jordan--Wigner transformation, we find 
\begin{equation}\label{eq:winding-onsager-basis}
    \begin{aligned}
        B_{m}^0 &=  \sum_k \cos(m x_k)\bigl[2 b_k^\dagger b_k - 1\bigr]\;, \\
        B_{m}^+ &= \ii \sum_k  \sin [m x_k]\, b^\dagger_k b^\dagger_{\pi -k} \;, \\
        B_{m}^- &= \ii \sum_k  \sin [m x_k]\, b_k b_{\pi -k} \;,
    \end{aligned}
\end{equation}
where $x_k= k - \pi/2$.
In the above, $b_k^{(\dagger)}$ is a Bogoliubov annihilation (creation) operator, and is related to the original fermion operators by 
\begin{equation}
    b_k = u_k a_k - \ii v_k a_{\pi -k}^\dagger\;, 
\end{equation}
where $u_k = \cos (\frac{\pi- 2k}{4})$ and $v_k = \sin(\frac{\pi-2k}{4})$.
The basis for the winding algebra \labelcref{eq:winding-onsager-basis}, $B_m^0$ and $B_m^\pm$, is analogous to $A_m^0$ and $A_m^\pm$, respectively, under the swap $a_k^{(\dagger)} \leftrightarrow b_k^{(\dagger)}$.
Therefore, using \cref{eq:Onsager-Loop} and the duality map \labelcref{eq:Onsager-duality-map}, we find 
\begin{equation}
    \begin{aligned}
        H_{2n}^{\xW} &= \sum_{k \in K} (2 \cos k)^{2n}\, h_k^{\xW}\; \text{ for } n\neq 0, \\
        E_{2n+1}^\xW &= \sum_{k \in K} (2 \cos k)^{2n+1}\, e_k^{\xW}\;, \\
        F_{2n+1}^\xW &= \sum_{k \in K} (2 \cos k)^{2n+1}\, f_k^{\xW}\;,
    \end{aligned}
\end{equation}
where we have introduced the $\mathfrak{sl}_2$ operators 
\begin{equation}
    \begin{aligned}
        e_k^{\xW} = -\ii b_k^\dagger b_{\pi-k}^\dagger\;, \quad f_k^{\xW} = - \ii b_k b_{\pi -k}\;, \quad h_{k}^{\xW} = n_k^{\xW} + n_{\pi -k }^{\xW} - 1\;;
    \end{aligned}
\end{equation}
here $n_k^{\xW} = b_k^\dagger b_k$, and the superscript $\xW$ emphasises that these are written in terms of fermion modes that diagonalise the winding charge.
Similar to the momentum algebra, we also define 
\begin{equation}
    H_0^\xW = \sum_{k} \left(b_k^\dagger b_k - \frac{1}{2}\right)\;.
\end{equation}
The algebra generated by $\{H_{2n}^\xW,\; E_{2n+1}^\xW,\; F_{2n+1}^\xW \mid n \in\mathbb{Z}_{\geq 0} \}$ provides a realisation of $\Bsl$, see \cref{sec:borel-review}, and is denoted by $\Bsx^\xW$.
\subsection{Degeneracies} \label{sec:xx-degen-analysis}
The analysis of degeneracies is analogous to the analysis in the $\obc$ case in \cref{sec:loop-obc}.
From the perspective of $\Bsx^{\xM/\xW}$, the modes of a momentum pair $(k, \pi-k)$, for $k \in K$, span a four-dimensional space \labelcref{eq:lattice-4-states} that decomposes into a fundamental evaluation representation and two trivial representations, $V_1(2 \cos k) \oplus 2 \cdot \mathbf{0}$. 
The evaluation parameter, $2 \cos(k)$, is immediately read off the expressions for $H_{2n}^{\xM/\xW}$, $E_{2n+1}^{\xM/\xW}$ and $F_{2n+1}^{\xM/\xW}$.

Unlike the $\obc$ case, these evaluation parameters are generally not distinct because $2 \cos(k) = 2 \cos(-k)$.
 Therefore, a single Borel algebra $\Bsx^{\xM}$ or $\Bsx^{\xW}$ does not result in irreducible multiplets of dimension $2^n$, for $n$ a non-negative integer.
 For instance, the four-dimensional multiplet spanned by 
 \begin{equation}
 \{ a_k^\dagger a_{-k}^\dagger \ket{\Omega^\pbc},\; a_k^\dagger a_{\pi+k}\ket{\Omega^\pbc},\; a_{\pi -k} a_{-k}^\dagger \ket{\Omega^\pbc},\; a_{\pi -k } a_{\pi+k} \ket{\Omega^\pbc}\}\;,
 \end{equation}
 with $|k|>\pi/2 $ and $|k|\neq \pi$, is reducible into an $\mathfrak{sl}_2$ triplet and a singlet because the evaluation parameters coincide. However, the combined momentum and winding algebras generate the Onsager algebra, $\langle\Bsx^{\xM}, \Bsx^{\xW}\rangle_{\rm Lie} \simeq \ons$, which has been shown to generate irreducible multiplets of dimension $2^n$ \cite{Vernier:2018han}.
 
We note that, at the Fermi points $k=\pm \pi/2$, the Bogoliubov modes become proportional to the original momentum modes or their adjoints, $b_{\pi/2} = a_{\pi/2}$ and $b_{-\pi/2} = -\ii a_{-\pi/2}^\dagger$.
Therefore, when restricted to the Fermi points, the generators of the Borel subalgebras $\Bsx^{\xM/\xW}$ are not linearly independent.
All generators act as zero except for the two charges $H_0^{\xM/\xW}$ which commute and act as a scalar multiple of the identity. 
Each occupation of the Fermi points, filled or empty, defines a one-dimensional representation of $\langle \Bsx^\xM,\; \Bsx^\xW \rangle_{\mathrm{Lie}}$, and tensoring with the one-dimensional representation does not affect irreducibility.

\subsection{Continuum limit and \texorpdfstring{$\cft$}{CFT} comparison} \label{sec:pbc-comparison}
To compare the $\cft$ with the periodic $\XX$ chain, we need to consider finite-size effects on the cylinder.
Denote the cylinder coordinate by $w = \tau + \ii x$, where $x \sim x + \ell$ and $z = e^{2 \pi w/\ell}$.
For lattice comparison, the charges of $W^\pm(z)$ on the cylinder are
\begin{align}
    \frac{1}{2\pi} \int_{0}^\ell \dd x\, W^\pm_{\cyl}(w) = \frac{1}{2\pi} \int_0^\ell \dd x  \left( \frac{\dd z}{\dd w}\right)^2 W^\pm(z) = \frac{2\pi}{\ell} W_0^\pm\;.
\end{align}
We see that this corresponds to rescaling all evaluation parameters by $2\pi/\ell$, with $\ell = L$ -- see \cref{sec:borel-review}.

We now take the continuum limit of $\Bsx^{\xM/\xW}$ by performing a series expansion in the momentum around the Fermi points, $k = \pm \pi/2$.
We find that 
\begin{equation}\label{eq:momentum-cont}
    \begin{aligned}
        E_{2n+1}^{\xM} &\approx \sum_{q>0} (2q)^{2n+1}(e_{q - \pi/2}^\xM + e_{-q+\pi/2}^\xM)\;, \\
        F_{2n+1}^{\xM} &\approx \sum_{q>0} (2q)^{2n+1}(f_{q- \pi/2}^\xM + f_{-q+\pi/2}^\xM)\;, \\
        H_{2n}^{\xM} &\approx \sum_{q>0} (2q)^{2n}(h_{q- \pi/2}^\xM + h_{-q+\pi/2}^\xM)\; \text{ for } n>0.
    \end{aligned}
\end{equation}
The parameter $q$ measures the fermion momentum relative to the Fermi point, $k = \pm \pi /2 \mp q$.
Of course, a similar expansion to \cref{eq:momentum-cont} can be performed for the winding algebra $\Bsx^{\xW}$ with the replacements $a^{(\dagger)}_k \leftrightarrow b^{(\dagger)}_k$.

However, for comparison with the $\cft$, it will be more useful to express the continuum limit of $\Bsx^{\xW}$ in terms of the original momentum-space fermions $a_k$, rather than the Bogoliubov quasiparticles $b_k$.
Performing the expansion around the Fermi points leads to
\begin{equation}\label{eq:winding-cont}
    \begin{aligned}
        F_{2n+1}^{\xW}  &\approx \sum_{q>0} (2q)^{2n+1} (-e_{q - \pi/2}^{\xM} + f_{-q+\pi/2}^{\xM})\;, \\
        E_{2n+1}^{\xW} &\approx \sum_{q>0}(2q)^{2n+1} (-f_{q-\pi /2}^{\xM} +  e_{-q+\pi/2}^{\xM})\;, \\
        H_{2n}^{\xW}  &\approx \sum_{q>0} (2q)^{2n}(-h_{q-\pi /2}^{\xM} +  h_{-q+\pi/2}^{\xM})\;.
    \end{aligned}
\end{equation}
We are now in a position to compare the continuum limit of the generators of $\Bsx^{\xM/\xW}$ \labelcref{eq:momentum-cont,eq:winding-cont} with the $\cft$ generators of $\Bs^{\cM/\cW}$ \labelcref{eq:CFT-loop-momentum-winding}.
First, let us comment on the lattice evaluation parameters versus the continuum evaluation parameters.
We first write $ k_{r} = \pm \pi/2 \mp 2 \pi r/L$, where $r>0$ is an integer or a half-integer, corresponding to the Ramond or Neveu--Schwarz sector in the $\cft$, respectively.
Identifying $q = 2 \pi r/L$ results in the lattice evaluation parameters, see \cref{eq:momentum-cont,eq:winding-cont}, being
\begin{equation}
    2q =  \left(\frac{2 \pi}{L}\right) (2 r) \;.
\end{equation}
Comparing with the start of this subsection, this is in full agreement with the $\cft$, including the finite-size prefactor.

We identify the right Fermi point, $k=\pi/2$, with the chiral sector and the left Fermi point, $k=-\pi/2$, with the anti-chiral sector.
The momentum algebra \labelcref{eq:momentum-cont} then suggests that we should identify 
\begin{equation}
    \begin{aligned}
        \sum_{q>0} (2q) ^{2n+1} e_{-q+\pi/2}^{\xM} \longleftrightarrow E_{2n+1}\;, \qquad \sum_{q>0} (2q) ^{2n+1} e_{q-\pi/2}^{\xM} \longleftrightarrow \overline{E}_{2n+1}\;,
    \end{aligned}
\end{equation}
where $E_{2n+1}$ ($\overline{E}_{2n+1}$) denote the (anti-)chiral operators in the $\cft$.
Similar identifications for the chiral $F_{2n+1}$ and $H_{2n}$ can be made (as well as for their anti-chiral counterparts).

Using these identifications, it is clear that the continuum limit of the winding algebra $\Bsx^{\xW}$ is related to the continuum limit of the momentum algebra $\Bsx^{\xM}$ by the (Chevalley) automorphism applied to the operators near one of the Fermi points.
For instance, at the left Fermi point $k=-\pi/2$ this automorphism would be:
\begin{equation}
    \begin{aligned}
        e^{\xM} &\mapsto - f^{\xM}\;, \\
        f^{\xM} &\mapsto - e^{\xM}\;, \\
        h^{\xM} &\mapsto - h^{\xM}\;.
    \end{aligned}
\end{equation}
This is the same automorphism that relates the expressions in the $\cft$ description, see \cref{eq:CFT-loop-momentum-winding}.

Finally, let us compare the mechanism leading to $2^n$ degeneracies, for $n$ a non-negative integer, in the $\pbc$ $\XX$ model and the bulk $\cft$ description.
The degeneracies in the $\cft$ were discussed in \cref{sec:cft-bulk-degen}, while they were discussed in \cref{sec:xx-degen-analysis} for the $\XX$ model.
In both cases, a single Borel subalgebra, $\Bsx^{\xM/\xW}$ or $\Bs^{\cM/\cW}$, does not enforce irreducible multiplets of dimension $2^n$ because there are coincident evaluation parameters.
On the lattice, $\Bsx^\xM$ and $\Bsx^\xW$ generate the Onsager algebra; in the continuum, $\Bs^\cM$ and $\Bs^\cW$ generate $\Bs\oplus \overline{\Bs}$, a subalgebra of the chiral and anti-chiral zero-mode algebra of $\aff{u}(1)_2$.
Both the Onsager algebra, $\ons$, and the subalgebra of the chiral and anti-chiral zero-mode algebra of $\aff{u}(1)_2$, $\Bs \oplus \overline{\Bs}$, enforce irreducible multiplets of dimension $2^n$.
This, together with the identification of generators and evaluation parameters, shows the correspondence between $\ons$ and $\Bs \oplus \overline{\Bs}$:
\begin{equation} \label{eq:ons-u1-correspondence}
    \boxed{
        \langle \Bsx^\xM, \Bsx^\xW \rangle_{\mathrm{Lie}} \simeq \ons \ \longrightarrow\ \langle \Bs^\cM, \Bs^\cW \rangle_{\mathrm{Lie}} \simeq \Bs \oplus \overline{\Bs}\;.
    }
\end{equation}

Our result \labelcref{eq:ons-u1-correspondence} is consistent with previous literature concerning the continuum limit of the Onsager algebra in the $\XX$ model \cite{Pace:2024oys} (or related fermion models, such as  Refs.~\cite{Lew-Smith:2026jqb,Kourkoulou:2026lzx,Chatterjee:2024gje,Misumi:2026xfu}). Most relevant for the $\XX$ model are Refs.~\cite{Pace:2024oys,Chatterjee:2024gje}, which consider the continuum limit of quantised $U(1)$ charges, or fixed-index Onsager generators.
In contrast, our Borel subalgebra generators on the lattice are linear combinations of Onsager generators.
The lattice generators, $H_{2n}^{\xM/\xW}$ ($E_{2n+1}^{\xM/\xW}$ and $F_{2n+1}^{\xM/\xW}$) are suppressed by finite-size effects of the form $1/L^{2n}$ ($1/L^{2n+1}$). 
The lattice generators only survive in the continuum limit after rescaling by $L^{2n}$ ($L^{2n+1}$).
%%%%%%%%%%%%%%%%%%%%%%%%%%%%%%
%%%%%%%%%%%%%%%%%%%%%%%%%%%%%%
%%%%%%%%%%%%%%%%%%%%%%%%%%%%%%
%%%%%%%%%%%%%%%%%%%%%%%%%%%%%%
%%%%%%%%%%%%%%%%%%%%%%%%%%%%%%
%%%%%%%%%%%%%%%%%%%%%%%%%%%%%%
%%%%%%%%%%%%%%%%%%%%%%%%%%%%%%
%%%%%%%%%%%%%%%%%%%%%%%%%%%%%%
%%%%%%%%%%%%%%%%%%%%%%%%%%%%%%

%%%%%%%%%%%%%%%%%%%%%%%%%%%%%%%%
%%%%%%%%%%%%%%%%%%%%%%%%%%%%%%%%
%%%%%%%%%%%%%%%%%%%%%%%%%%%%%%%%
%%%%%%%%%%%%%%%%%%%%%%%%%%%%%%%%
%%%%%%%%%%%%%%%%%%%%%%%%%%%%%%%%
\section{Conclusions} \label{sec:conclusion}
In this work, we have determined the continuum limit of the Onsager algebra symmetry in the $\XX$ model.
The Onsager algebra symmetry flows to the Lie algebra generated by the zero modes of the $\aff{u}(1)_2$ generating fields, $\{J(z),\; W^\pm(z),\; \overline{J}(\overline{z}),\; \overline{W}^\pm(\overline{z}) \}$, which is isomorphic to $\Bs\oplus\overline{\Bs}$, see \cref{eq:ons-u1-correspondence}.
This correspondence was motivated by comparing open boundary $\XX$ model partition functions with the partition functions of the compactified free boson boundary conformal field theory.
We showed that the $\XX$ model with open boundary conditions and no boundary fields has a symmetry algebra realising the Borel subalgebra of the $\mathfrak{sl}_2$ loop algebra, which results in irreducible multiplets of dimension $2^n$ for $n$ a non-negative integer.
We then constructed the analogous Borel subalgebra in the Dirac fermion (boundary) conformal field theory, whose representations enforce irreducible multiplets of dimension $2^n$.

With periodic boundary conditions in the $\XX$ model (and even lattice length $L$), we showed that the Onsager algebra admits two subalgebras, $\Bsx^{\xM}$ and $\Bsx^{\xW}$, that are isomorphic to the Borel subalgebra of the loop algebra of $\mathfrak{sl}_2$ and whose Cartan elements contain the integer-quantised momentum charge and winding charge, respectively.
The relation between the lattice Borel algebras and the continuum Borel algebras is shown in \cref{eq:ons-u1-correspondence} and \cref{fig:lattice-cft-symmetry}.
The algebra generated by $\Bsx^\xM$ and $\Bsx^\xW$ is the Onsager algebra, resulting in irreducible multiplets of dimension $2^n$.
After rescaling the generators by powers of $L/2\pi$, the lattice algebras $\Bsx^{\xM/\xW}$ flow to the continuum $\Bs^{\cM/\cW}$.
The continuum algebras, $\Bs^\cM$ and $\Bs^\cW$, do not commute.
However, linear combinations of generators and commutators of $\Bs^\cM$ and $\Bs^\cW$ reconstruct the two commuting chiral and anti-chiral Borel subalgebras, $\Bs \oplus \overline{\Bs}$.
The individual algebras, $\Bs^\cM$ or $\Bs^\cW$, do not enforce irreducible multiplets of dimension $2^n$, whereas the commuting algebras $\Bs \oplus \overline{\Bs}$ do.

Our results suggest many directions for future work, some of which are already in progress.
First, other quantum lattice models (including interacting ones) have the Onsager algebra symmetry \cite{Vernier:2026kxf, Vernier:2018han,Miao:2021pyh,Miao:2020irt,Hou:2023jkr}, and their $\cft$ descriptions are known, for instance, in the $\XXZ$ model at arbitrary root of unity values of anisotropy. The correspondence between the Onsager algebra and the appropriate $\cft$ zero-mode algebra should be made more precise. Results for the $N$-state generalisations of the $\XX$ model (in the sense of Ref.~\cite{Vernier:2018han}), which are the higher-spin generalisation of the $\XXZ$ model at root of unity values of anisotropy, will be reported in the sequel of this manuscript. 
While we have constructed a zero mode subalgebra of $\aff{u}(1)_2$, it would be interesting to construct the entire $W$-algebra on the lattice in the $\XX$ model, analogous to the construction of Ref.~\cite{Gainutdinov:2012qy} for symplectic fermions.

\subsection*{Acknowledgements}

J.H.\ and T.Q.\ are grateful to David Ridout, Ethan Fursman, and Maik Sarve for useful discussions. 
J.H.\ and T.Q.\ thank the MATRIX Institute for its hospitality during the research programme \emph{Integrable Dynamics: from Stochastic Evolution to Quantum Dynamics}, where part of this work was carried out. 
Y.M.\ has received support under the Major Research Program of PSL Research University ``Statistical Physics and Mathematics'' launched by PSL Research University and implemented by ANR with the references ANR-10-IDEX-0001.
The authors acknowledge the use of ChatGPT and Claude Opus 5.5 for exploration, finding literature, assistance with writing code (such as the TikZ graphic, \cref{fig:lattice-cft-symmetry}) and assistance with proof reading and editing.
The authors take full responsibility for the manuscript and reported results.
This research was supported by the Commonwealth through an Australian Government Research Training Program Scholarship [DOI: \url{https://doi.org/10.82133/C42F-K220}].

\appendix
\crefalias{section}{appendix}

\section{Non-diagonal boundary details}\label{app:XX-non-diag} \label{sec:T-duality-XX}
In this appendix, we discuss non-diagonal boundary conditions for the open $\XX$ chain.
\subsection{Non-diagonal boundaries}
\label{subsec:nondiagonal}
The open boundary $\XX$ model is given in \cref{eq:Ham-OBC}.
We set $\alpha_Z = \beta_Z =0$.
The choice of boundary fields and the form of the preserved quantised winding charge is dependent on whether the chain length is odd or even.

\paragraph{Chain length even.} This discussion is related to rows 5 and 6 of \cref{tab:obc-summary}; we first discuss row 6.
For even chain lengths, first set $\alpha_X = -\beta_Y = 1/\sqrt{2}$, while $\alpha_Y$ and $\beta_X$ are arbitrary.
With these parameters, the $\obc$ Hamiltonian commutes with the winding charge:
\begin{equation}
    \begin{aligned}
        H &= \sum_{j=1}^{L-1}(X_j X_{j+1} + Y_j Y_{j+1}) + \left(X_1 + {\alpha_Y}{\sqrt 2} Y_1\right) + \left(-Y_L + {\beta_X}{\sqrt 2} X_L\right)\;, \label{eq:winding-ham-even} \\
        Q_{\xW}^\obc & = \frac{Y_1 - X_L}{4} + \frac{1}{4}\sum_{n=1}^{(L-2)/2}(-Y_{2n-1} X_{2n} + X_{2n} Y_{2n+1} ) - \frac{1}{4}Y_{L-1} X_L\;.
    \end{aligned}
\end{equation}
When $\alpha_Y = \beta_X = 0$, the Hamiltonian has additional conserved operators,
\begin{equation}\label{eq:Qw-ladder-even}
    \begin{aligned}
        Q_\xW^{+,\obc} &=-\frac{1}{4}\sum_{j=1}^L Z_j + \frac{1}{4}\sum_{n=0}^{(L-2)/2}[X_{2n}Z_{2n+1} X_{2n+2} + Y_{2n+1}Z_{2n+2} Y_{2n+3}] \\
        &\quad -  \frac{\ii}{4}\left[\sum_{n=1}^{(L-2)/2}(X_{2n} X_{2n+1} - Y_{2n} Y_{2n+1}) - \sum_{n=0}^{(L-2)/2}(X_{2n+1} X_{2n+2} - Y_{2n+1} Y_{2n+2})\right] - \frac{\ii}{4}(X_1 + Y_L)\;, \\
        Q_\xW^{-,\obc} &= (Q_\xW^{+,\obc})^\dagger\;,
    \end{aligned}
\end{equation}
where $X_0 := 1$ and $Y_{L+1}:=-1$.
These operators satisfy $[Q_\xW^\obc, Q_\xW^{\pm,\obc}] = \pm Q_\xW^{\pm,\obc}$.
The bulk densities of $Q_\xW^{\pm,\obc}$ are precisely the bulk densities of $B_1^\pm$, see \cref{eq:Onsager-duality-map}.
The additional boundary terms ensure that $Q_\xW^{\pm,\obc}$ commutes with the Hamiltonian, and changes the charge $Q_\xW^\obc$ by $\pm 1$.

The previous discussion pertains to row 6 of \cref{tab:obc-summary}.
Row 5 of \cref{tab:obc-summary} can be obtained from row 6 by inserting a $\mathbb{Z}_2$ momentum defect in the bulk of the Hamiltonian, winding charge $Q_\xW^\obc$ and charged operators $Q_\xW^{\pm, \obc}$, and then fusing the momentum defect to the boundary -- for related discussions in the Ising model, see Ref.~\cite{Fukusumi:2020irh}.
Fusing the defect to the boundary leaves the bulk densities unchanged, but modifies boundary terms.
Fusing the defect to the right boundary maps $\beta_Y \mapsto - \beta_Y$, explaining the relative negative sign between row 5 and 6 of \cref{tab:obc-summary}.
Moreover, the $\bcft$ partition function before inserting and fusing the defect is $\chi_{-1}^{(2)}$, and is $\chi_{1}^{(2)}$ after inserting and fusing the $\mathbb{Z}_2$ momentum defect.
From the discussion in \cref{sc:FreeBosonBCFT}, this is also expected.
\paragraph{Chain length odd.} The discussion below is relevant for rows 3 and 4 of \cref{tab:obc-summary}; we first discuss row 3.
For odd chain length, first set $\alpha_X = \beta_X = 1/\sqrt{2}$, while $\alpha_Y$ and $\beta_Y$ are arbitrary.
With these parameters, the $\obc$ Hamiltonian commutes with the winding charge:
\begin{equation}
\begin{aligned}
H &= \sum_{j=1}^{L-1} (X_j X_{j+1} + Y_j Y_{j+1}) + \left(X_1 + {\alpha_Y}{\sqrt{2}} Y_1\right) + \left(X_L + {\beta_Y}{\sqrt{2}} Y_L\right)\;,\label{eq:winding-ham-odd} \\
    Q_{\xW}^\obc &= \frac{Y_1 - Y_L}{4} - \frac{1}{4} \sum_{n=1}^{(L-1)/2}(Y_{2n-1} X_{2n} - X_{2n} Y_{2n+1})\;,
\end{aligned}
\end{equation}
where we have written the Hamiltonian for convenience.
When $\alpha_Y = \beta_Y = 0$, the $\obc$ Hamiltonian and winding charge are unitarily equivalent to the open boundary Hamiltonian and winding charge first written in Ref.~\cite{UlrichRittenberg2000}.
Moreover, for $\alpha_Y = \beta_Y = 0$, the Hamiltonian has additional conserved operators $Q_\xW^{\pm ,\obc}$, whose forms are similar to \cref{eq:Qw-ladder-even}, and change the $Q_\xW^\obc$ charge by $\pm 1$.

Similar to the even length chain, row~4 is related to row~3 by inserting a $\mathbb{Z}_2$ momentum defect in the  bulk of the Hamiltonian, winding charge $Q_\xW^\obc$ and charged operators $Q_\xW^{\pm,\obc}$ and then fusing the defect to the boundary -- see the above discussion of the even length chain.

\paragraph{Extracting BCFT partition functions.}
Following Ref.~\cite{BilsteinUlrich2000}, we use the parameterisation
\begin{equation}\label{eq:BU-params}
\begin{aligned}
    \alpha_X &= R_\alpha \cos( \pi \lambda)\;, \\
    \alpha_Y &= -R_\alpha  \sin( \pi \lambda)\;,\\
    \beta_X &= R_\beta \cos( \pi (\lambda+\rho))\;, \\
    \beta_Y &= -R_\beta  \sin( \pi (\lambda+\rho))\;.
\end{aligned}
\end{equation}
Ref.~\cite{BilsteinUlrich2000} found the relation between $\lambda,\, \rho$ and the angle $\Delta \theta$ \labelcref{eq:DD-partition-functions} to be
\begin{align}
    \frac{\Delta \theta}{2\pi} = \begin{cases}
        \frac{\rho}{2}\;, & L \text{ odd} \\
        \frac{\rho + 1}{2}\;, & L \text{ even}\;.
    \end{cases}
\end{align}
Similar to the case of diagonal boundary conditions, the values of $\Delta \theta$ for even and odd numbers of lattice sites are related by fusing the lattice translation symmetry defect, $e^{\ii \pi(Q_{\cM} + Q_{\cW})}$, to the boundary -- cf. the discussion below \cref{eq:Phi-shift}.

Using the parameterisation in \cref{eq:BU-params}, it is straightforward to verify rows 3 -- 6 of \cref{tab:obc-summary}.

\subsection{T-duality perspective}
The open boundary Hamiltonians that preserve a winding charge, \cref{eq:winding-ham-odd,eq:winding-ham-even}, can be determined through lattice $T$-duality arguments.
This method is certainly not the most efficient way to determine the open boundary Hamiltonians, \cref{eq:winding-ham-odd,eq:winding-ham-even}, but does showcase that lattice $T$-duality interchanges Dirichlet and Neumann boundary conditions.
Explicitly, $T$-duality in the free boson states that Dirichlet (Neumann) boundary conditions for the boson field are $T$-dual to Neumann (Dirichlet) boundary conditions for the dual boson field.
Since Neumann (Dirichlet) boundary conditions preserve the momentum (winding) symmetry, the $T$-dual boundary conditions preserve the dual winding (momentum) symmetry.
These statements can be replicated in the $\XX$ model.

To that end, we start with the dual $\dXX$ model with open boundary conditions that preserve the dual momentum symmetry $Q_{\dM}$ (see Ref.~\cite{Pace:2024oys} for a detailed derivation of the bulk densities):
\begin{equation} \label{eq:obc-dham-dmomentum}
    \begin{aligned}
        H_{\dXX}^\obc &= \sum_{j=2}^{L-1}(X_j + Z_{j-1} X_j Z_{j+1}) + X_1(1 + Z_2) + (1+ Z_{L-1}) X_L + \alpha Z_1 + \beta Z_L\;,\\
        Q_{\dM}^\obc &= -\frac{Z_1 + (-1)^L Z_L}{4} - \frac{1}{4} \sum_{j=1}^{L-1} (-1)^j Z_j Z_{j+1}\;,
    \end{aligned}
\end{equation}
with $\alpha,\beta \in \mathbb{R}$.
For both odd and even chain lengths, the dual Hamiltonian commutes with the dual momentum charge, $[ H_{\dXX}^\obc, Q_{\dM}^\obc] = 0 $.

Next, we use a slightly modified form of the $T$-duality unitary $U_T$ in Ref.~\cite{Pace:2024oys}.\footnote{Our unitary is related to Ref.~\cite{Pace:2024oys} by a lattice translation $T$.
Explicitly,
\begin{equation}
    U_T = \prod_{n=0}^{L/2-1} 
    \left(e^{\ii \frac{\pi}{4}Z_{2n+2}} e^{\ii \frac{\pi}{4} X_{2n+2}} e^{- \ii \frac{\pi}{4} X_{2n+1}} CZ_{2n+1,2n+2}\right)\;.\nonumber
\end{equation}}
This acts on the Pauli matrices as 
\begin{equation} \label{eq:T-unit}
\begin{aligned}
 U_T X_j U_T^{-1} &= 
 \begin{cases}
   X_j X_{j+1}, & j\text{ odd}\;, \\
   Y_{j-1} Y_{j}, & j\text{ even}\;, 
 \end{cases}\; \qquad 
U_T Y_j U_T^{-1} = 
 \begin{cases}
   Z_j X_{j+1}, & j\text{ odd}\;, \\
   Y_{j-1} Z_{j}, & j\text{ even} \;.
 \end{cases} 
 \end{aligned}
\end{equation}
The $T$-duality unitary was constructed for an even chain length; for an odd chain length and open boundary conditions, it must be modified. 

\paragraph{Even chain length.} We can apply the $T$-duality unitary $U_T$ \labelcref{eq:T-unit} to the dual Hamiltonian \labelcref{eq:obc-dham-dmomentum} and dual momentum charge straightforwardly.
The result is the open boundary Hamiltonian and winding charge, \cref{eq:winding-ham-even}.
The boundary fields in the dual model are related to those in the $\XX$ model by $\alpha = -\sqrt{2} \alpha_Y$ and $\beta = \sqrt{2} \beta_X$.

\paragraph{Odd chain length.} The $T$-duality unitary is only defined for an even number of lattice sites.
For $L$ odd, we can modify this unitary by
\begin{align}
    U_{T,\text{odd}} = U_T e^{-\ii \frac{\pi}{4} X_L}\;,
\end{align}
where $U_T$ acts on the first $L-1$ sites and the final term acts only on site $L$, mapping $X_L \mapsto X_L$, $Z_L \mapsto - Y_L$, and $Y_L \mapsto Z_L$.
Interestingly, we can extend the $T$-duality unitary to an odd number of sites for an open boundary chain, but not for a periodic chain.
Applying $U_{T,\text{odd}}$ to the dual Hamiltonian and dual momentum charge \labelcref{eq:obc-dham-dmomentum} results in the open boundary $\XX$ chain and winding charge, \cref{eq:winding-ham-odd}.
The boundary fields of the dual model are related to the boundary fields of the $\XX$ model by $\alpha = -\sqrt{2} \alpha_Y$ and $\beta= - \sqrt{2} \beta_Y$.

\subsection{Duality perspective}\label{app:duality-perspective}

In the following, we show that the open $\XX$ model with certain non-diagonal boundary fields is directly related to the open $\XX$ model~\eqref{eq:openXXHam} through a Kramers--Wannier like duality.

We consider a Kramers--Wannier like duality operator $D^{(p)}$ that performs a lattice gauging of the $\mathbb{Z}_2$ parity operator 
\begin{equation}
    \Pi_L = \prod_{j=1}^L Z_j \; ,
\end{equation}
satisfying
\begin{equation}
    D^{(p)} Z_j = X_{j-1} X_j D^{(p)} \; , \quad D^{(p)} X_j X_{j+1} = Z_j D^{(p)} \; , \quad X_0 = 1 \; , \,\, X_L = p \; ,
\end{equation}
where $p = \pm 1$ is the eigenvalue of the parity operator $\Pi_L$ and the two boundary terms $X_0$ and $X_L$ are scalars and fixed.

We note that the duality operator $D^{(p)}$ maps a state in Hilbert space $(\mathbb{C}^2)^{\otimes L}$ to another state in Hilbert space $(\mathbb{C}^2)^{\otimes (L-1)}$, and $D \, \Pi_L = D$. Moreover, we can express the duality operator $D$ as a bond-dimension-2 matrix product operator, satisfying
\begin{equation}
    D^{(p)} \cdot (D^{(p)})^\dagger = \mathbf{1} \in \mathrm{End} ((\mathbb{C}^2)^{\otimes (L-1)}) \; .
\end{equation}

In addition to the duality operator, we consider a unitary transformation $R_L \in \mathrm{End} ((\mathbb{C}^2)^{\otimes L})$
\begin{equation}
    R_L = \prod_{j=1}^L \exp \left( \frac{- \mathsf{i} \pi \, j}{4} Z_j \right) \; .
\end{equation}
Combining the unitary transformations and the duality operator, we have
\begin{equation}
    \big( R_{L-1}^\dagger D^{(p)} R_L \big) \cdot H_L  \cdot \big( R_{L-1}^\dagger D^{(p)} R_L \big)^\dagger = \widetilde{H}_{L-1}^{(p)} \; , 
\end{equation}
where
\begin{equation}
\begin{split}
    & H_L = \sum_{j=1}^L \left( X_j X_{j+1}+ Y_j Y_{j+1} \right) \in \mathrm{End} ((\mathbb{C}^2)^{\otimes L} ) \; , \\
    & \widetilde{H}_{L-1}^{(p)} = \sum_{j=1}^{L-2} \left( X_j X_{j+1}+ Y_j Y_{j+1} \right) + \left[ X_1 + p \cos \frac{\pi L}{2} X_{L-1} - p \sin \frac{\pi L}{2} Y_{L-1} \right] \in \mathrm{End} ((\mathbb{C}^2)^{\otimes (L-1)}) \; .
\end{split}
\end{equation}

From the property of the duality operator $D^{(p)}$, we observe that the spectrum of the even ($p=+1$) sector of $H_L$ coincides with the one of $\widetilde{H}_{L-1}^{(+1)}$, while the spectrum of the odd ($p = -1$) sector of $H_L$ coincides with the one of $\widetilde{H}_{L-1}^{(-1)}$.

In particular, we focus on the $p=+1$ case, where we recover the Hamiltonian considered in \cref{sec:XX-obc},
\begin{equation}
    \widetilde{H}_{L-1}^{(+1)} = \begin{cases}
        \displaystyle \sum_{j=1}^{L-2} \left( X_j X_{j+1}+ Y_j Y_{j+1} \right) + ( X_1 + X_{L-1} )  \; , \quad L \,\, \mathrm{mod} \,\, 2 = 1 \; , \\
        \displaystyle \sum_{j=1}^{L-2} \left( X_j X_{j+1}+ Y_j Y_{j+1} \right) + ( X_1 - Y_{L-1} )  \; , \quad L \,\, \mathrm{mod} \,\, 2 = 0 \; ,
    \end{cases}
\end{equation}
where the Borel symmetry $\Bsl$ of $H_L$ is reminiscent of that of $\widetilde{H}_{L-1}^{(+1)}$, demonstrated in \cref{subsec:nondiagonal}.

\section{Standard presentation of \texorpdfstring{$\Bsl$}{b(sl2)}} \label{app:borel-standard}
Denote the $\mathfrak{sl}_2$ loop algebra generators by $\{e_n,\;f_n,\;h_n \mid n \in \mathbb{Z}\}$,
subject to the relations
\begin{equation}
    \begin{aligned}
        [e_n,f_m] &= h_{n+m}\;,\\
        [h_n, f_m] & = - 2 f_{n+m}\;,\\
        [h_n, e_m] & = 2 e_{n+m}\;,
    \end{aligned}
\end{equation}
while all other brackets vanish.
The Borel subalgebra is generated by $\langle h_0, f_0, e_1 \rangle_{\mathrm{Lie}} \simeq \Bsl$.
Our symmetric presentation of $\Bsl$ in \cref{sec:borel-review} is $\langle h_0, f_1, e_1 \rangle_{\mathrm{Lie}}$.
The standard presentation of $\Bsl$ is related to our symmetric presentation by the following isomorphism of the generators:
\begin{equation}
    \begin{aligned}
        h_n &\mapsto h_{2n}\;, \\
        f_n &\mapsto f_{2n+1}\;, \\
        e_n & \mapsto e_{2n-1}\;.
    \end{aligned}
\end{equation}
It can be checked that the above maps leave the commutators invariant.

\section{Relations between four algebras}
\label{app:relationsalg}

Here we summarize the relations between the four Lie algebras that appear in this article: the $\mathfrak{sl}_2$ loop algebra, its Borel subalgebra, the Onsager algebra $\ons$, and a fixed-point subalgebra $\mathsf{B}^{\sf W} \simeq \mathsf{B}^{\sf M} : = \mathsf{B} \subset \ons$. We write $L_w(\mathfrak{sl}_2)$ and $L_t(\mathfrak{sl}_2)$ for the loop algebra in the loop variables $w$ and $t$, respectively. To distinguish between their Borel subalgebras, we denote them by $\mathfrak{b}(L_{w/t^2}(\mathfrak{sl}_2))$ for the loop variable $w$ or $t^2$.\footnote{In the main text we do not need such a refined distinction, and denote the Borel subalgebra by $\Bsl$.} The four algebras are related by
\begin{equation}
    \mathfrak{b}(L_{t^2}(\mathfrak{sl}_2)) \overset{I}{\longleftarrow} \mathsf{B} \subset \ons \overset{\iota}{\hookrightarrow} L_w(\mathfrak{sl}_2) \, ,
\end{equation}
where $I$ is an isomorphism from $\mathsf{B}$ onto the Borel subalgebra $\mathfrak{b}(L_{t^2}(\mathfrak{sl}_2))$, and the embedding $\iota$ identifies $\ons$ with the fixed-point subalgebra of an involution $\Omega$ of $L_w(\mathfrak{sl}_2)$.

The loop algebra
\begin{equation}
    L_w(\mathfrak{sl}_2) = \mathfrak{sl}_2 \otimes \mathbb{C}[w, w^{-1}]
\end{equation}
has a basis $h_n = h \otimes w^n$, $e_n = e \otimes w^n$, $f_n = f \otimes w^n$ ($n \in \mathbb{Z}$), where $e, f, h$ are the Chevalley generators of $\mathfrak{sl}_2$. Its nonvanishing brackets are
\begin{equation}
    [h_m , e_n] = 2 e_{m+n} \, , \quad [h_m , f_n] = -2 f_{m+n} \, , \quad [e_m , f_n] = h_{m+n} \, .
\end{equation}
The Onsager algebra is embedded in $L_w(\mathfrak{sl}_2)$ by $\iota(A_0^0) = 2h_0$ and 
\begin{equation}
    \iota (A_n^0) = h_n + h_{-n} \, , \quad \iota (A_n^+) = e_n - e_{-n} \, , \quad \iota (A_n^-) = -( f_n - f_{-n} ) \, , \qquad n \geq 1 \, .
\end{equation}
The image of $\iota$ is precisely the fixed-point subalgebra $L_w(\mathfrak{sl}_2)^{\Omega}$ of the involutive automorphism
\begin{equation}
    \Omega:\ L_w(\mathfrak{sl}_2) \to L_w(\mathfrak{sl}_2) \, , \quad \Omega (h_n) = h_{-n} \, , \quad \Omega (e_n) = -e_{-n} \, , \quad \Omega (f_n) = -f_{-n} \, .
\end{equation}

Similarly, $\mathsf{B}$ is the fixed-point subalgebra of $\ons$ under the involutive automorphism
\begin{equation}
    \Theta:\ \ons \to \ons \, , \quad \Theta (A_n^0) = (-1)^n A_n^0 \, , \quad \Theta (A_n^{\pm}) = (-1)^{n+1} A_{n}^{\pm} \, .
\end{equation}
It has basis $\{ A_{2n}^0 , A_{2n+1}^+ , A_{2n+1}^- \}_{n \in \mathbb{Z}_{\geq 0}}$ and is generated by $A_0^0$ and $A_1^{\pm}$, i.e.\ $\mathsf{B} = \langle A_0^0 , A_1^+ , A_1^- \rangle_{\rm Lie}$. Under $\iota$, these generators are mapped to
\begin{equation}
    \iota (A_{0}^0) = h \, , \quad \iota (A_{1}^+) = e \, (w - w^{-1}) \, , \quad \iota (A_{1}^-) = -f \, (w - w^{-1}) \, .
\end{equation}

Now set $t = (w - w^{-1})$ and consider the loop algebra
$L_{t^2}(\mathfrak{sl}_2) = \mathfrak{sl}_2 \otimes \mathbb{C}[t^2, t^{-2}]$, with basis
\begin{equation}
    \widetilde{h}_n = h \otimes t^{2n} \, , \quad \widetilde{e}_n = e \otimes t^{2n} \, , \quad \widetilde{f}_n = f \otimes t^{2n} \, , \qquad n \in \mathbb{Z} \, .
\end{equation}
Its Borel subalgebra $\mathfrak{b}(L_{t^2}(\mathfrak{sl}_2))$ is generated by $\widetilde{h}_0$, $\widetilde{e}_0$ and $\widetilde{f}_1$, and has a basis $\{ \widetilde{h}_n , \widetilde{e}_n \}_{n \geq 0} \cup \{ \widetilde{f}_n \}_{n \geq 1}$. The isomorphism
\begin{equation}
    I : \mathsf{B} \to \mathfrak{b} (L_{t^2}(\mathfrak{sl}_2))
\end{equation}
is determined by its values on the generators,
\begin{equation}
    I(A_0^0) = \widetilde{h}_0 \, , \quad I(A_1^+) = \widetilde{e}_0 \, , \quad I(A_1^-) = -\widetilde{f}_1 \, .
\end{equation}
That these assignments extend to an isomorphism follows from the fact that $w^{2n} + w^{-2n}$ and $(w^{2n+1} - w^{-2n-1})/(w - w^{-1})$ are polynomials of degree $n$ in $t$, so that
\begin{equation}
    \iota(\mathsf{B}) = h \otimes \mathbb{C}[t^2] \, \oplus \, e \otimes t \, \mathbb{C}[t^2] \, \oplus \, f \otimes t \, \mathbb{C}[t^2] \, .
\end{equation}
The map $I \circ \iota^{-1}$ leaves the $h$-component unchanged and rescales the $e$- and $f$-components by $(w - w^{-1})^{-1}$ and $(w - w^{-1})$, respectively. This rescaling preserves the Lie bracket and maps $\iota(\mathsf{B})$ onto $\mathfrak{b}(L_{t^2}(\mathfrak{sl}_2))$.

\section{Conserved charges of the open \texorpdfstring{$\mathsf{XX}$}{XX} model}\label{app:conserved-charges-open-xx}

The conserved charges of the open $\mathsf{XX}$ model that form a representation of $\mathsf{B}^{\sf M}$ or $\Bsl$ can be expressed nicely in terms of fermionic bilinears (with local density) and the Chebyshev polynomials of the first kind.

To begin with, we express the first three charges using the Jordan--Wigner transformation~\eqref{eq:JordanWigner}
\begin{equation}
\begin{split}
    & A_0^0 = \sum_{j=1}^L Z_j = 2 \sum_{j=1}^L \big( c_j^\dagger c_j - \frac{1}{2} \big) \, , \\ 
    & A_1^+ = - \mathsf{i} \sum_{j=1}^{L-1} (-1)^j \sigma^+_j \sigma^+_{j+1} = \mathsf{i} \sum_{j=1}^{L-1} (-1)^j c_j^\dagger c_{j+1}^\dagger \, , \\ 
    & A_1^- = \mathsf{i} \sum_{j=1}^{L-1} (-1)^j \sigma^-_j \sigma^-_{j+1} = -\mathsf{i} \sum_{j=1}^{L-1} (-1)^j c_{j+1} c_j \, .
\end{split}
\end{equation}
It is straightforward to check that all three charges commute with the open $\mathsf{XX}$ Hamiltonian~\eqref{eq:openXXHam}.

We define the $L \times L$ hopping matrix $h$ and the staggering matrix $S$ as
\begin{equation}
    h_{j k} = - \frac{1}{2} \left( \delta_{j,k+1} + \delta_{k,j+1} \right) \,  , \quad S_{jk} = (-1)^j \delta_{j,k} \, , \quad j, k \in \{ 1 , 2, \dots, L \} \, ,
\end{equation}
where $h$ is a tridiagonal matrix and $S$ is a diagonal matrix satisfying $h S = - S h$. Moreover, we define the vector $\vec{c} = (c_1, c_2, \dots, c_L)^{\rm T}$ and the covector $\vec{c}^\dagger = (c_1^\dagger , c_2^\dagger , \dots, c_L^\dagger )$. The higher-order generators in $\mathsf{B}$ are
\begin{equation}
\begin{split}
    & A_{2n}^0 = 2 (-1)^n \left( \vec{c}^\dagger \cdot T_{2n}(h) \cdot \vec{c} - \frac{1}{2} \mathrm{tr} \big( T_{2n}(h) \big)  \right)  \, , \\
    & A_{2n+1}^+ = \mathsf{i}(-1)^{n+1} \vec{c}^\dagger \cdot S \cdot T_{2n+1}(h) \cdot (\vec{c}^\dagger )^{\rm T}  \, , \\
    & A_{2n+1}^- = \mathsf{i}(-1)^{n+1} \vec{c}^{\rm T} \cdot S \cdot T_{2n+1}(h) \cdot \vec{c} = \left( A_{2n+1}^+ \right)^\dagger \, ,
\end{split}
\end{equation}
where the Chebyshev polynomial of the first kind $T_n(x)$ is defined as
\begin{equation}
    T_{n} (\cos q) = \cos (n \, q) \, , 
\end{equation}
satisfying the recursive relation
\begin{equation}
    T_{n+1} (x) = 2 x T_n (x) - T_{n-1} (x) \, , \quad T_0 (x) = 1 \, , \quad T_1 (x) = x \, .
\end{equation}

For example, we have
\begin{equation}
\begin{split}
    A_2^0 & = c^\dagger_1 c_1 + c^\dagger_L c_L - 1 - \sum_{j=1}^{L-2} \left( c_j^\dagger c_{j+2} + c_{j+2}^\dagger c_j \right) \, , \\
    & = \frac{1}{2}(Z_1 + Z_L) + \sum_{j=1}^{L-2} \left( \sigma^+_j Z_{j+1} \sigma^-_{j+2} + \sigma^-_j Z_{j+1} \sigma^+_{j+2} \right) \, .
\end{split}
\end{equation}

The generators $\{ A_{2n}^0, A_{2n+1}^\pm \}$ form a representation of the algebra $\mathsf{B}^{\sf M}$ while commuting with the open $\mathsf{XX} $ Hamiltonian \eqref{eq:openXXHam}, i.e.\ they are conserved charges of the open $\mathsf{XX} $ model.

\bibliographystyle{utcaps}
\bibliography{bibliography}

\end{document}